\documentclass[a4paper,fleqn]{cas-sc}

\usepackage[authoryear]{natbib}

\usepackage{comment}

\hypersetup{citecolor=red,linkcolor=black}

\usepackage{booktabs}

\ExplSyntaxOn
\cs_set:Npn \__first_footerline:
  {
    \group_begin:
    \small\sffamily
    \ifnum\theblind>0\relax
    \else
      \__short_authors:
    \fi
    \group_end:
  }
\ExplSyntaxOff

\newcommand{\rev}[1]{#1}

\begin{document}
\let\WriteBookmarks\relax
\def\floatpagepagefraction{1}
\def\textpagefraction{.001}

\shorttitle{A dual elastic network model of stress transmission in disordered fiber-matrix composites}
\shortauthors{A. Rabiee and T. Petersen}

\title [mode = title]{A Dual Elastic Network Model of Stress Transmission in Disordered Fiber-Matrix Composites}

\author[1]{Amirmahdi Rabiee}[orcid=0009-0002-2984-3688]

\author[1,2]{Thomas Petersen}[orcid=0000-0002-9514-6269]
\cormark[1]
\ead{thomasp3@usc.edu}

\affiliation[1]{organization={Sonny Astani Department of Civil and Environmental Engineering, University of Southern California},
            city={Los Angeles},
            state={California},
            postcode={90089},
            country={USA}}

\affiliation[2]{organization={Department of Aerospace and Mechanical Engineering, University of Southern California},
            city={Los Angeles},
            state={California},
            postcode={90089},
            country={USA}}

\cortext[1]{Corresponding author}

\begin{abstract}
Stress transmission in fiber-matrix composites depends on fiber area fraction, phase stiffness contrast, and fiber arrangement. We develop a dual elastic network model (DENM) for two-dimensional composites with aligned fibers. An inclusion network on the Delaunay triangulation of the fiber centers and a matrix network on the dual Voronoi tessellation carry stress in their respective phases and are coupled by cage tethers. Local spring stiffnesses are assigned using a Hill decomposition of the asymptotic homogenization solution for an ordered hexagonal fiber array, reproducing the ordered-lattice moduli by construction. Disordered microstructures are generated through uncorrelated and interattractively correlated Monte Carlo displacements and characterized by a disorder index. Comparisons with finite-element method (FEM) simulations of identical microstructures, spanning stiffness contrasts from 0.01 to 100, show that the DENM predicts phase load partitioning and disorder-induced stiffening for stiff fibers but underestimates softening for compliant fibers. In the FEM, disorder softens composites with compliant fibers and stiffens those with stiff fibers. In both models, the moduli approximately collapse onto empirical master curves governed by area fraction, disorder index, and stiffness contrast. Percolation analysis of mean-stress maps shows that disorder shifts the stress-percolation threshold consistently with changes in the moduli. In correlated microstructures, inclusions aggregate into geometrically connected, fiber-rich domains. Despite this percolation, neither model exhibits a stiffness transition. A two-level estimate instead indicates that aggregation acts gradually through the aggregates' internal area fraction and connectivity.
\end{abstract}

%% Graphical abstract
% \begin{graphicalabstract}
% \includegraphics{}
% \end{graphicalabstract}

%% Research highlights
% \begin{highlights}
% \item Research highlight 1
% \item Research highlight 2
% \end{highlights}


\maketitle

\section{Introduction}
The stress transmission and the development of macroscopic stiffness of composite media are fundamentally governed by the arrangement of microstructural phases and their stiffness contrasts. An important class of microstructure is the matrix-inclusion morphology, which pervades biological, geological, and engineered materials. In biological tissues, the extracellular matrix and cytoskeleton are organized as polymer networks that surround volume-conserving cells or structural inclusions~\citep{van2019emergence,gillies2011structure}; the architecture of human skeletal muscle imaged by \citet{gillies2011structure} offers an excellent visual example. A similar matrix-inclusion microstructure appears in plant tissue, where stiff cellulose fibers are embedded in a softer lignin-hemicellulose matrix~\citep{agarwal2006raman,zollfrank2004microstructure}. Synthetic analogs include hydrogel-nanoparticle composites for healthcare applications~\citep{gaharwar2014nanocomposite} and fiber-reinforced polymer composites for lightweight structural applications~\citep{bakis2002fiber}. Geological and geologically derived materials with well-defined matrix-inclusion morphologies include sedimentary deposits such as debris flows and glacial tillites, as well as cement and concrete~\citep{ulm2004concrete,petersen2016early}, in which stiff clinker particles or reinforcing aggregate particles are embedded in a more compliant calcium-silicate-hydrate or cement paste matrix. Common to these materials is that the inclusions, whether stiffer or more compliant than the matrix, are seldom arranged in a regular pattern; here we consider two-dimensional composites of aligned cylindrical fibers in a continuous matrix at finite stiffness contrast.

Disorder and percolation are central to stress transmission and stiffness development in matrix-inclusion morphologies. The macroscopic mechanical response depends not only on the volume-averaged partitioning of the inclusion phase, but also on its spatial distribution and on whether the phase forms a connected, load-bearing pathway through the microstructure. Rigidity-percolation theory~\citep{feng1984percolation,kantor1984elastic,jacobs1995generic} established that a disordered network becomes mechanically rigid at a threshold above that of geometric connectivity, since a rigid backbone must also suppress hypostatic (or floppy) modes of deformation. The synthesis of these ideas by \citet{sahimi1994applications} extends this framework to continuum matrix-inclusion composites, showing how effective elastic moduli evolve nonlinearly and can vanish near a percolation threshold as the connectivity of the load-bearing phase changes. Recently, \citet{laubie2017stress,laubie2017disorder} demonstrated with lattice-element simulations that stress in disordered two-dimensional porous solids organizes into extended stress chains reminiscent of granular materials, that the degradation of stiffness originates from stress concentrations around aggregates of pores, and that failure follows the percolation of overloaded regions across the sample. Taken together, this body of work suggests viewing stress transmission and stiffness in disordered matrix-inclusion media as a connectivity problem, in which percolation concepts help predict how a disordered microstructure transitions from compliant to rigid and localizes load into a minority subset of the microstructure. Connectivity is, however, only one aspect of the arrangement. \citet{gorgogianni2025correlation} benchmarked Mori--Tanaka homogenization against the correlation-function-dependent bounds of \citet{milton1981bounds_a,milton1981bounds_b} for randomly arranged, polydisperse fiber composites; validated against finite element simulations, the Mori--Tanaka shear modulus loses accuracy with rising fiber area fraction while the bounds remain accurate throughout, showing that an accurate stiffness estimate must account for the arrangement of the fibers and not only their area fraction.

Less clear is whether the connectivity view carries over to fiber composites at \textit{finite} stiffness contrast, in which the matrix remains \textit{continuous}. There, the inclusions can percolate geometrically across narrow matrix gaps without forming a continuous stiff phase. In the limit of rigid inclusions, such gaps do act as load-bearing connections: the classical asymptotics of \citet{flaherty1973elastic}, since proved rigorously by \citet{kang2020proof}, show that the effective elastic moduli of densely packed arrays diverge as the gaps close, and \citet{berlyand2001network} showed that the effective response of a random dispersion of nearly touching inclusions reduces to that of a discrete network of gaps, in which connectivity is decisive. These results rely, however, on the contrast being infinite. At finite contrast, the stress in a matrix gap remains bounded however narrow the gap becomes~\citep{li2003estimates}. A scalar analog of this problem --- steady conduction through a packed bed of particles more conductive than the surrounding matrix --- shows how the contrast and gap width influence connectivity. \citet{batchelor1977thermal} found that the flux between two nearly touching particles grows as the gap closes only up to a threshold, below which the particles behave as if touching and the flux is limited by the particles rather than by the gap. By analogy, inclusions in near-contact transmit load as a stiff bridge only if the gap remains stiffer than the inclusions it connects. Thus, one may presume, whether geometrically percolated aggregates of inclusions also carry a continuous load path depends on the contrast and the gap width. Elastic percolation at finite contrast has been studied in random multiphase materials whose stiff phase is itself contiguous~\citep{chen2016elasticity}, rather than formed by inclusions separated by matrix. Finite element studies of particle- and fiber-reinforced composites find that the aggregation of inclusions changes the macroscopic stiffness only moderately~\citep{segurado2003numerical,tarasovs2026modelling} while raising the local stresses substantially~\citep{segurado2003numerical}, but they do not ask whether the aggregates percolate, or whether the stress itself does. Whether the geometric percolation of inclusions across matrix gaps translates into a percolation of stress, and into a distinct transition in macroscopic stiffness, therefore remains open for composites of finite contrast.

Discrete elastic network (lattice) models, which represent a heterogeneous continuum by a network of springs \citep{ostoja2002lattice}, offer a natural setting for these questions. Here, load transfer is resolved bond-by-bond, so that load paths and their percolation can be identified directly. Such models have been used to capture the non-affine, strain-stiffening response of disordered fiber networks \citep{kabla2007nonlinear,sheinman2012nonlinear,picu2011mechanics}, and to relate non-affine bond-level deformation to macroscopic elastic softening or stiffening in random spring networks more generally~\citep{didonna2005nonaffine,alexander1998amorphous}. Building on this foundation, we develop a dual elastic network model (DENM) of two-dimensional fiber composites and compare it with finite element simulations of the same microstructures. The reference for the model is the ordered arrangement of inclusions with the same global area fraction, described by classical homogenization theories such as the Mori--Tanaka scheme~\citep{mori1973average}, which integrates an effective matrix phase into Eshelby's solution for the ellipsoidal inclusion problem \citep{eshelby1957determination}, or by higher-order schemes such as the asymptotic homogenization of \citet{bravo2012unified} for a hexagonally ordered arrangement of cylindrical inclusions. Our DENM is composed of two tethered networks: a network representing the inclusion phase --- constructed from the Delaunay triangulation of its centers --- and a network representing the matrix phase --- constructed from the dual Voronoi tessellation. The spring constants of the two networks are then constrained to locally reproduce the asymptotic homogenization of \citet{bravo2012unified} and are assigned phase-specific stiffnesses using micromechanical strain-concentration decomposition~\citep{zaoui2002continuum}. To produce a set of microstructural realizations at a prescribed global area fraction of the inclusions and inclusion-matrix stiffness contrast, an initially ordered system of inclusions is disordered systematically by either uncorrelated or interattractive Monte Carlo displacements. We ask how far a network calibrated only on the ordered arrangement reproduces the local stresses and effective moduli of the disordered microstructures; how disorder, separated from changes in area fraction and stiffness contrast, concentrates stress into load paths and drives the macroscopic stiffness below, or in some regimes above, its ordered value; how the qualitative character of this degradation or enhancement depends on the sign and magnitude of the stiffness contrast; and whether this behavior is controlled by the percolation of the local stress, by the percolation of the inclusion aggregates, or by the disorder itself.

\section{Materials and Methods}

\begin{figure}[pos=tbp]
\centering
\includegraphics[width = 0.9\linewidth]{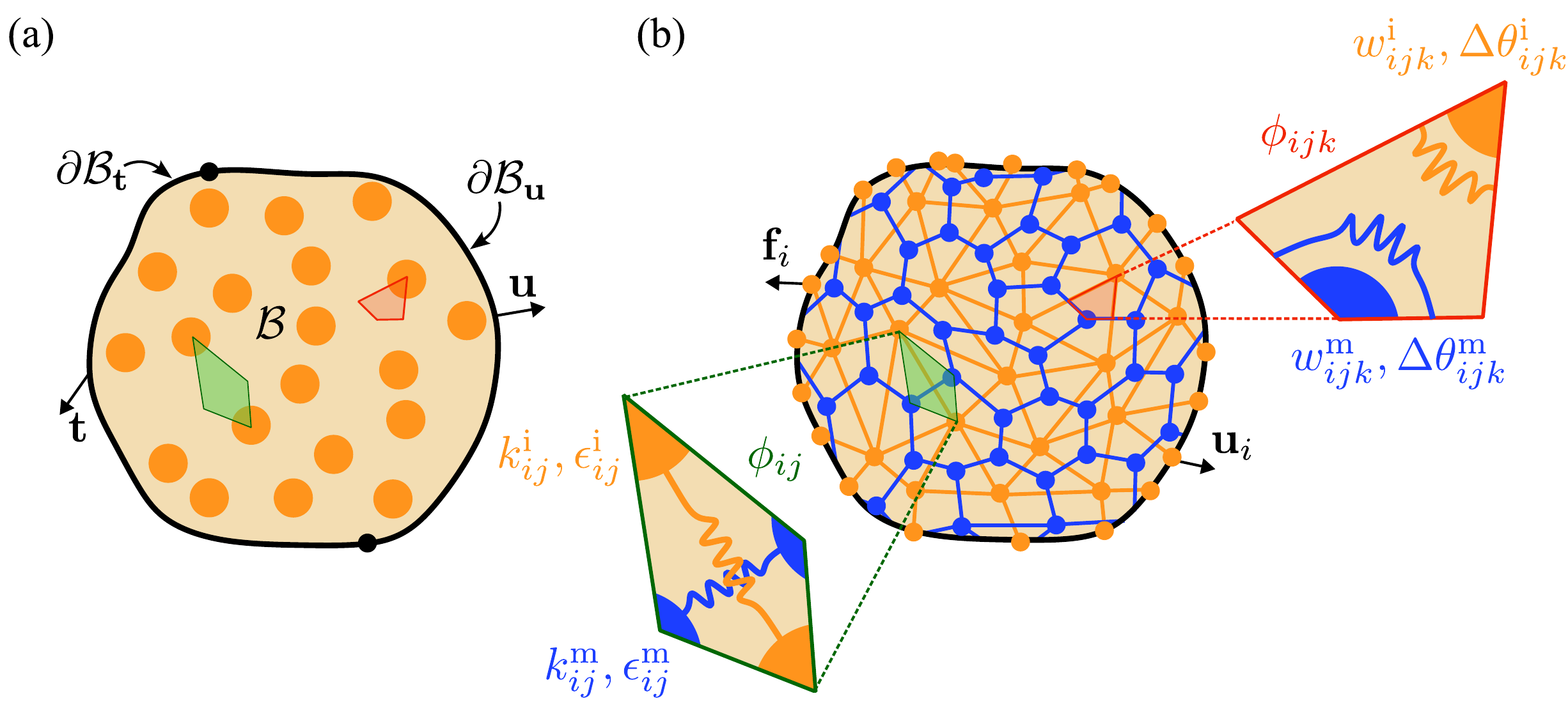}
\caption{(a) Representative elementary volume of a two-dimensional matrix-inclusion composite subjected to mixed traction ($\partial\mathcal{B}_\mathrm{t}$) and displacement ($\partial\mathcal{B}_\mathrm{u}$) boundary conditions. (b) The dual elastic network constructed from the microstructure: the inclusion network (orange) connects inclusion centers via Delaunay triangulation, with two-body stretching springs $k_{ij}^\mathrm{i}$ and three-body bending springs $w_{ijk}^\mathrm{i}$; the matrix network (blue) connects nodes placed at the circumcenters of the Delaunay triangles, i.e., at the vertices of the Voronoi cells of the inclusion centers, and has its own two- and three-body springs $k_{ij}^\mathrm{m}$ and $w_{ijk}^\mathrm{m}$. Each inclusion node is tethered to the vertices of its Voronoi cell, from which its displacement is interpolated with mean-value coordinates (the cage tether, Eq.~(\ref{eq:tether})), and each network independently carries stress and strain within its respective phase such that nodal forces $\mathbf{f}_i$ are recovered from the elastic free energy of the combined, tethered system. The green and red quadrilaterals in panels (a) and (b) indicate the areas of influence of example two- and three-body springs, respectively.}
\label{fig:networks}
\end{figure}

\subsection{Continuum mechanics equations}
In this study we consider the mechanics of a two-dimensional \textit{heterogeneous} elastic material. In the absence of body forces, the conservation of linear momentum of the solid is written as
\begin{equation}
\label{eq:momentum_balance_cont}
\nabla\cdot \boldsymbol{\sigma}=\mathbf{0},
\end{equation}
where $\boldsymbol{\sigma}$ is the Cauchy stress tensor. The heterogeneity of the material is endowed by cylindrical inclusions, whose axes are aligned out-of-plane, in the $\mathbf{e}_3$-direction. The diagram in Figure~\ref{fig:networks} portrays a representative in-plane microstructure of the material. We indicate the domain of the matrix phase by $\mathcal{B}_\mathrm{m}$ and that of the inclusion phase by $\mathcal{B}_\mathrm{i}$. Thus, the \textit{local} elasticity tensor $\mathbf{c}$ is isotropic and phase-dependent, taking the form
\begin{equation}
\label{eq:stiffness_field}
\mathbf{c}(\mathbf{x}) =
\begin{cases}
\mathbf{c}_\mathrm{m} = 3K_\mathrm{m}\mathbb{J} + 2G_\mathrm{m}\mathbb{K} & \text{if } \mathbf{x} \in \mathcal{B}_\mathrm{m} \\
\mathbf{c}_\mathrm{i} = 3K_\mathrm{i}\mathbb{J} + 2G_\mathrm{i}\mathbb{K} &\text{if } \mathbf{x} \in \mathcal{B}_\mathrm{i},
\end{cases}
\end{equation}
where $\mathbf{c}_\mathrm{m}$ and $\mathbf{c}_\mathrm{i}$ are the elastic, isotropic stiffness tensors of the matrix and inclusion phases, respectively. The bulk and shear moduli of each phase --- $K_p$ and $G_p$ --- are used to express the stiffness tensor with the help of $\mathbb{K}=\mathbb{I}-\mathbb{J}$ and $\mathbb{J}=J_{ijkl}=(1/3)\delta_{ij}\delta_{kl}\mathbf{E}_{ijkl}$, where $\mathbf{E}_{ijkl}=\mathbf{e}_i\otimes\mathbf{e}_j\otimes\mathbf{e}_k\otimes\mathbf{e}_l$ and $\mathbb{I}=(1/2)(\delta_{ik}\delta_{jl}+\delta_{il}\delta_{jk})\mathbf{E}_{ijkl}$ is the symmetric fourth-order identity tensor. In our study, we permit the inclusions to be either stiffer than or more compliant than the matrix phase and normalize all stress quantities by the shear stiffness of the matrix, such that Eq.(\ref{eq:stiffness_field}) can be written as
\begin{equation}
\label{eq:stiffness_field_nondim}
\tilde{\mathbf{c}}(\mathbf{x}) =
\begin{cases}
\tilde{\mathbf{c}}_\mathrm{m} = 3\beta\mathbb{J} + 2 \mathbb{K} & \text{if } \mathbf{x} \in \mathcal{B}_\mathrm{m} \\
\tilde{\mathbf{c}}_\mathrm{i} = 3\alpha\mathbb{J} + 2\gamma\mathbb{K} &\text{if } \mathbf{x} \in \mathcal{B}_\mathrm{i},
\end{cases}
\end{equation}
where $\alpha\equiv K_\mathrm{i}/G_\mathrm{m}$, $\gamma\equiv G_\mathrm{i}/G_\mathrm{m}$, and $\beta\equiv K_\mathrm{m}/G_\mathrm{m}$. The linear elastic constitutive relation for the heterogeneous solid then reads as
\begin{equation}
\tilde{\boldsymbol{\sigma}}=\left(\tilde{k}(\mathbf{x})-\frac{2}{3}\tilde{g}(\mathbf{x})\right)\mathrm{tr}\,\boldsymbol{\epsilon}\,\mathbf{I} + 2 \tilde{g}(\mathbf{x})\boldsymbol{\epsilon}.
\end{equation}
Above, $\mathbf{I}=\delta_{ij}\mathbf{e}_i\otimes\mathbf{e}_j$ is the rank-2 identity tensor, $\tilde{k}(\mathbf{x})=\beta$ ($\tilde{k}(\mathbf{x})=\alpha$) and $g(\mathbf{x})=1$ ($g(\mathbf{x})=\gamma$) if $\mathbf{x}\in\mathcal{B}_\mathrm{m}$ ($\mathbf{x}\in\mathcal{B}_\mathrm{i}$), and we used tildes to designate dimensionless quantities. We refrain from using tildes in the forthcoming text as appropriate for notational simplicity.

\subsection{Construction of heterogeneous two-dimensional fiber-composite domains}
\label{sec:microstructures}

\begin{figure}[pos=tbp]
    \centering
    \includegraphics[width=1\textwidth]
    {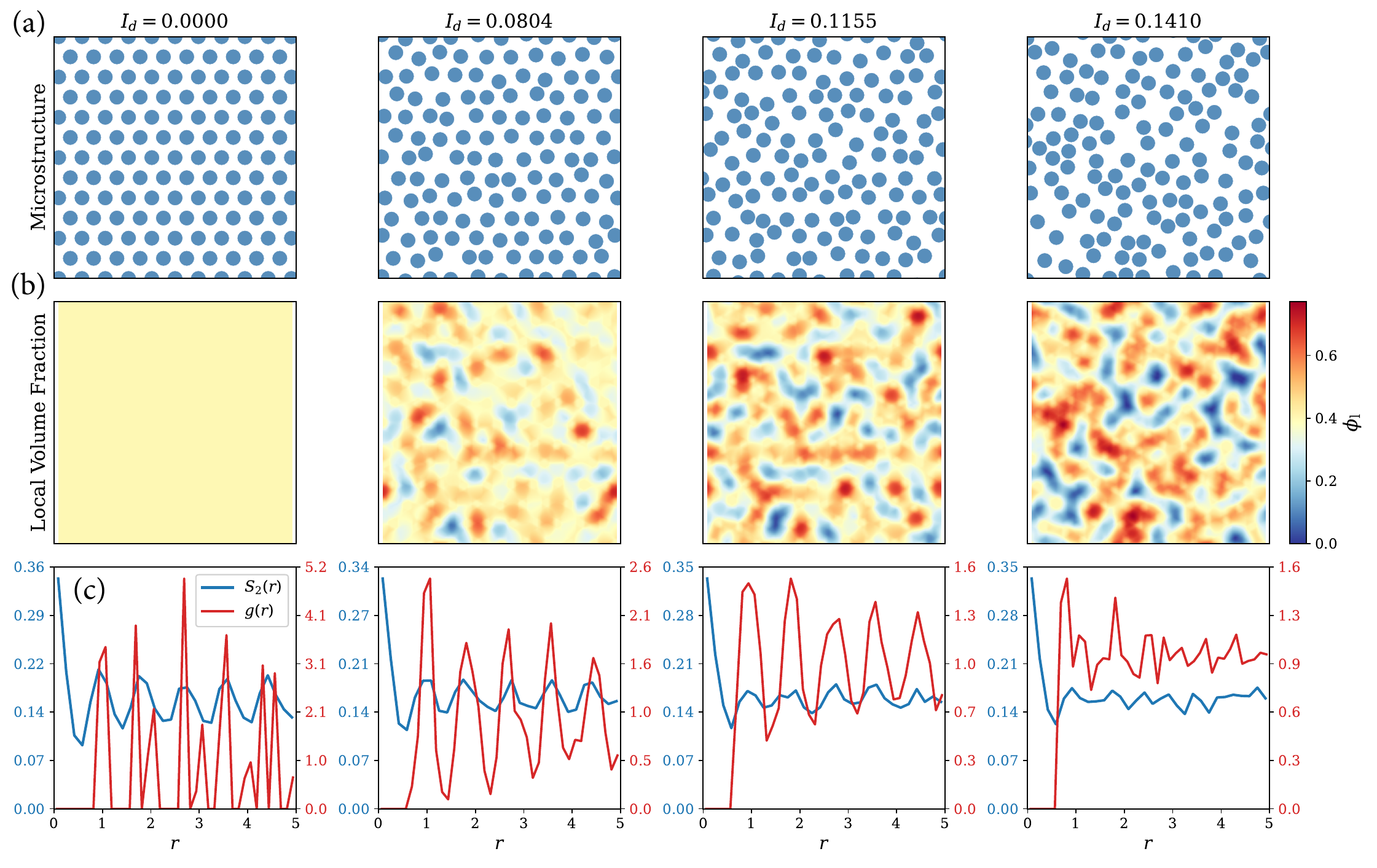}
    \caption{Order-to-disorder progression for the uncorrelated microstructure-generation protocol, from the ordered lattice ($I_\mathrm{d}=0$, left) to the largest disorder index sampled (right). In each panel, row (a) shows the inclusion microstructure; row (b) shows the local area fraction field $\phi_\ell(\mathbf{x})$ on a common color scale; row (c) shows the two-point correlation function $S_2(r)$ (blue) and the radial distribution
    function $g(r)$ (red) of the inclusion centers.}
    \label{fig:disorder_displacement}
\end{figure}

\begin{figure}[pos=tbp]
    \centering
    \includegraphics[width=1\textwidth]
    {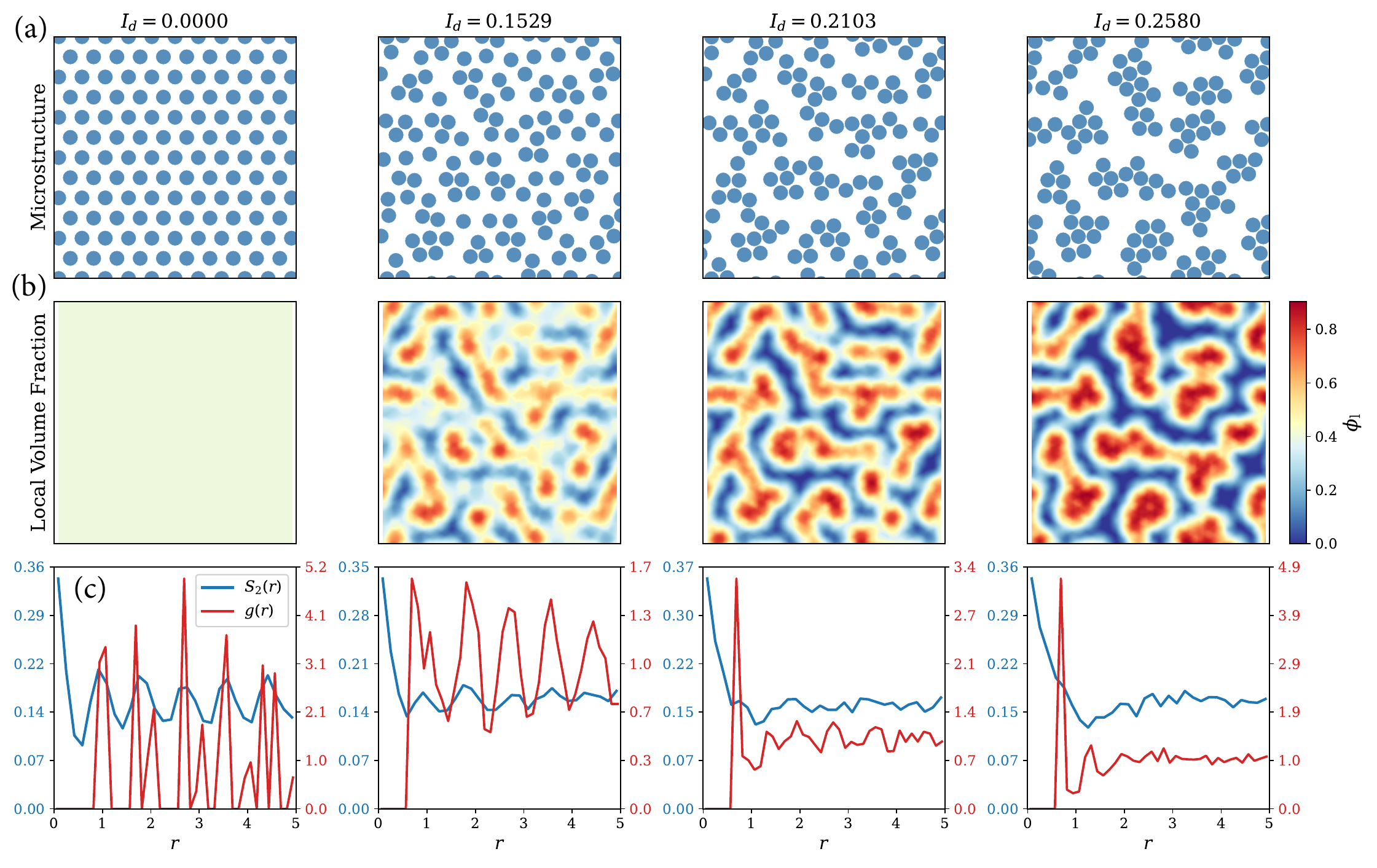}
    \caption{Order-to-disorder progression for the correlated microstructure-generation protocol, which includes interattractive displacements between inclusions, from the ordered lattice ($I_\mathrm{d}=0$, left) to the largest disorder index sampled (right). In each panel, row (a) shows the inclusion microstructure; row (b) shows the local area fraction field $\phi_\ell(\mathbf{x})$ on a common color scale; row (c) shows the two-point correlation function $S_2(r)$ (blue) and the radial distribution function $g(r)$ (red) of the inclusion centers.}
    \label{fig:disorder_attraction}
\end{figure}

Disordered microstructures were generated by perturbing an initially ordered, periodic hexagonal (triangular) packing of $N = N_1 \times N_2$ identical cylindrical inclusions of radius $R$ inside a rectangular unit cell $L_x \times L_y$ with commensurate lattice spacing $\ell_x=\ell$ and $\ell_y = \ell\sqrt{3}/2$. The dimensions of the domain are chosen to permit a periodic arrangement of hexagonal tiles, choosing the geometry to be approximately square $L_\mathrm{x}\approx L_\mathrm{y}$. Starting from this reference state, disorder was introduced using a Monte Carlo random-displacement procedure. In each Monte Carlo step, every inclusion center, visited in random order, is assigned a trial displacement with a uniformly distributed direction and a magnitude drawn uniformly from $[0,\delta_\mathrm{max}]$, where $\delta_\mathrm{max}=(\ell-2R)/4$ is a quarter of the gap between neighboring inclusions of the ordered lattice ($\delta_\mathrm{max}/\ell=0.106$ to $0.030$ for $\phi=0.3$ to $0.7$); the step size is ramped up to $\delta_\mathrm{max}$ over the first 50 steps. Optionally, to offer a second correlated variant of the microstructure generation, a short-range attractive bias between neighboring inclusions $i$ and $j$ was introduced. Here, a quadratic potential decaying between a cutoff of distance of $d_\mathrm{cut}=4R$ and contact $d_\mathrm{cont}=2R$ promotes correlated aggregation by supplying an added deterministic displacement component $\boldsymbol{\delta}^\mathrm{att}_{i}=(\lambda/\delta_\mathrm{max})\sum_j\boldsymbol{\delta}_{ij}=(\lambda/\delta_\mathrm{max}) \sum_j(d_\mathrm{cut}-d_{ij})\mathbf{n}_{ij}/(d_\mathrm{cut}-d_\mathrm{cont})$ to the Monte Carlo procedure; $\lambda=\delta_\mathrm{max}/2$ is a small interaction strength controlling the importance of $\boldsymbol{\delta}^\mathrm{att}_i$ relative to its stochastic displacement, and $\mathbf{n}_{ij}$ is a unit vector pointing from the center of inclusion $i$ to the center of inclusion $j$. We refer to the groups of closely spaced inclusions that form in this way as inclusion aggregates, and reserve the term cluster for the connected regions of high stress in the percolation analysis of Section~\ref{sec:percolation}. Each trial move is accepted if it does not violate the hard-core non-overlap constraint, $d_{ij} \geq 2R$, which restricts the center-to-center distance between inclusions. Without the attractive bias, the inclusion positions are therefore correlated only through this excluded-volume constraint, which imposes the short-range order of hard disks (a vanishing $g(r)$ below contact and a nearest-neighbor peak); we refer to these microstructures as uncorrelated in this sense, and to those generated with the attractive bias as interattractive. Distances are evaluated with the minimum-image convention of the periodic cell. Each sequence is stopped once $I_\mathrm{d}^2$, the squared disorder index defined below, changes by less than $1\%$ over the last 8 steps for the uncorrelated and by less than $0.5\%$ over the last 20 steps for the interattractive protocol, or after 200 and 1000 steps, respectively; many uncorrelated sequences reach the 200-step limit. \rev{Ten realizations of increasing disorder, from the ordered lattice to the one closest to saturation of the disorder,} are selected at values of $I_\mathrm{d}^2$ evenly spaced between zero and its final value to represent the full order-to-disorder transition. Panel rows (a) in Figures~\ref{fig:disorder_displacement} and \ref{fig:disorder_attraction} provide examples of microstructures generated with increasing degrees of disorder for the uncorrelated and inter-attractive protocols, respectively. The arrest criterion for the inter-attractive systems is chosen to advance the early stage of phase-separation between inclusion-rich and inclusion-poor domains, though prevents late stage coarsening of the microstructure\footnote{Continuing the inclusion-displacement procedure \textit{ad infinitum} leads to two simply-connected domains of either inclusion-rich or inclusion-poor phase.}. Using this protocol, we generated systems of varying sizes $N$ --- to investigate finite-size effects --- and global inclusion area fractions $\phi=2\sqrt{3}\pi R^2/(3\ell^2)$ --- to investigate the influence of packing. Each \rev{replicate} uses its own random seed, shared by its uncorrelated and interattractive sequences.

Structural disorder is quantified using the disorder index proposed in~\citet{laubie2017disorder}. The inclusion and matrix phases are rasterized onto a fine periodic binary grid and convolved with a normalized Wigner--Seitz-cell kernel~\citep{AshcroftMermin1976Ch4} of the parent lattice (a hexagon of area equal to one primitive cell, $L_xL_y/N$), yielding a local area-fraction field $\phi_\ell(\mathbf{x})$ --- the fraction of inclusion phase contained in a Wigner--Seitz-cell centered at each point $\mathbf{x}$. For the perfectly ordered lattice, $\phi_\ell(\mathbf{x})$ is spatially uniform and equal to $\phi$; positional randomization redistributes the phases and produces spatial fluctuations in $\phi_\ell$. The disorder index is defined as the standard deviation of this field,
\begin{equation}
    I_\mathrm{d} = \sqrt{\left(\langle \phi_\ell(\mathbf{x})^2\rangle-\phi^2\right)},
    \label{eq:disorder_index}
\end{equation}
which vanishes for the ideal lattice ($I_\mathrm{d}=0$) and grows in progression of the Monte Carlo displacements, saturating once the inclusion arrangement approaches the disordered state of hard disks at the same area fraction in the absence of inter-attraction and peaking prior to coarsening of the phase-separating structure in the presence of inter-attraction. Evidence of stiffness degradation due to disorder~\citep{laubie2017disorder} motivates the use of $I_\mathrm{d}$ as the primary order parameter tracked across \rev{the realizations of increasing disorder} in Section~\ref{sec:results}; it is a finite-window, real-space measure of the same fluctuation content captured more generally by the two-point probability function $S_2(r)$ and the pair (radial) distribution function $g(r)$ defined below and in~\citet{torquato2002random}: $I_\mathrm{d}^2$ reduces to $S_2(0) - \phi^2$ in the limit of a point-scale window, and its growth reflects the same loss of long-range positional correlation that manifests in the progressive broadening and decay of the near-neighbor peaks of $g(r)$ as the lattice disorders. More precisely, since $\phi_\ell$ is the inclusion indicator function $\chi$ averaged with the normalized Wigner--Seitz kernel $w$, its variance integrates the two-point autocovariance of the microstructure, $I_\mathrm{d}^2=\int (w\star w)(\mathbf{r})\,[S_2(\mathbf{r})-\phi^2]\,\mathrm{d}\mathbf{r}$, where $S_2(\mathbf{r})=\langle\chi(\mathbf{x})\chi(\mathbf{x}+\mathbf{r})\rangle$ and the autocorrelation $w\star w$ of the kernel vanishes for $|\mathbf{r}|>2\ell/\sqrt{3}$. The disorder index is therefore a scalar, fixed-window variance: it retains the two-point correlations of the microstructure at separations below about one lattice spacing, but not their arrangement over larger distances, nor higher-order information such as the connectivity of the inclusions.

The row (b) panels in Figures~\ref{fig:disorder_displacement} and~\ref{fig:disorder_attraction} show the local area-fraction field $\phi_\ell(\mathbf{x})$ as a real-space map of where the inclusion phase is locally dense or depleted relative to the mean composition. In the ordered state, the field is uniform; as disorder grows, the field becomes heterogeneous, indicating local accumulation and depletion of inclusions. Under purely random displacement, the fluctuations in $\phi_\ell$ are comparatively diffuse and isotropic, whereas the attraction-biased protocol produces elongated, patchy concentration bands associated with correlated aggregation. This spatial heterogeneity is the local manifestation of the disorder captured (in an averaged sense) by $I_\mathrm{d}$.

Panel rows (c) in Figures~\ref{fig:disorder_displacement} and~\ref{fig:disorder_attraction} show the pair statistics $S_2(r)$ and $g(r)$ for microstructures generated with similar $I_\mathrm{d}$ to panel rows (a) though of larger size $N$ to better display the expected metrics as $N\to\infty$. The two-point probability function,
\begin{equation}
    S_2(r) = P\{\mathbf{x}\in\mathcal{B}_\mathrm{i},\ \mathbf{x}+\mathbf{r}\in\mathcal{B}_\mathrm{i}\},
    \label{eq:S2}
\end{equation}
where $S_2(0)=\phi$ and $S_2(r\to\infty)\to\phi^2$, is the probability that two points within the domain separated by distance $|\mathbf{r}|=r$ both lie in the inclusion phase $\mathcal{B}_\mathrm{i}$, and is a continuum analog of $I_\mathrm{d}$, encoding the variance and spatial structure of $\phi_\ell$. The radial distribution function,
\begin{equation}
    g(r) = \frac{1}{\rho}\left\langle \frac{1}{N}\sum_{i}\sum_{j\neq i}\frac{\delta(r-r_{ij})}{2\pi r}\right\rangle, \qquad \rho = N/(L_xL_y),
    \label{eq:gr}
\end{equation}
is the density of inclusion-center pairs at separation $r$, normalized by the density $\rho$ expected for an uncorrelated (Poisson) arrangement, and is therefore most sensitive to the discrete, particle-scale packing.

For the ordered lattice, both functions oscillate with the triangular-lattice periodicity ($g(r)$ showing sharp coordination peaks, $S_2(r)$ matching oscillations). Under the random displacement protocol, these peaks broaden and decay --- farthest neighbors losing correlation first --- until $g(r)\to 1$ and $S_2(r)\to\phi^2$ for large $r$; this relaxation process accompanies the approach of $I_\mathrm{d}$ to an asymptote. The attraction-biased sequence disorders differently: $\phi_\ell(\boldsymbol{x})$ develops elongated bands of inclusion-rich and inclusion-poor regions consistent with early-stage spinodal decomposition. In our two-dimensional analysis the spinodal decomposition forces either the inclusion-rich or the inclusion-poor regions to percolate space, depending on $\phi$. Relative to the randomly perturbed microstructures, Figure~\ref{fig:disorder_attraction}(c) shows $g(r)$'s first-neighbor peak to grow taller and narrower (excess near-contact pairs) and its higher-order peaks to decay faster (shorter-range correlation), while $S_2(r)$ decays more slowly at small $r$ before similarly settling to $\phi^2$. The excess aggregation and the resulting depletion inflate $I_\mathrm{d}$ above the degree of disorder achievable under strictly random displacements. The broad decay of $S_2$ in the attraction-biased case measures the characteristic size of the aggregates, while the steep decay of $S_2$ in the uncorrelated case measures the inclusion size.

\subsection{A dual, tethered network of disordered springs}
\label{sec:dual_network}

To represent the mechanics of the two-phase microstructure, we build a pair of coupled elastic graphs from the Delaunay triangulation~\citep{Delaunay1934} of the inclusion centers and its dual Voronoi tessellation~\citep{voronoi1908nouvelles}. The Delaunay triangulation connects each inclusion to its nearest neighbors and is diagrammatically depicted in Figure~\ref{fig:networks} by the orange graph; it defines the \textit{inclusion network}, whose nodes sit at the inclusion centers. Each Delaunay triangle also defines a circumcenter, which necessarily lies in the matrix phase so long as the inclusions are equisized and precluded from touching --- restrictions imposed in this study. Connecting the circumcenters of adjacent triangles (equivalently, the vertices of the Voronoi tessellation of the inclusion centers) defines a second graph, shown in blue in Figure~\ref{fig:networks}, which we refer to as the \textit{matrix network}. The vertices of the Voronoi cell of each inclusion are matrix-network nodes, and the two networks are coupled through this cell. Each inclusion-network node is tethered to the displacements of the vertices of its own Voronoi cell, so that the matrix-network nodes carry the independent degrees of freedom; we elaborate on the tethered evaluation of the networks in Section~\ref{sub-sec:elastic-energy-and-force-balance} below.

\begin{figure}[pos=tbp]
\centering
\includegraphics[width = 0.9\linewidth]{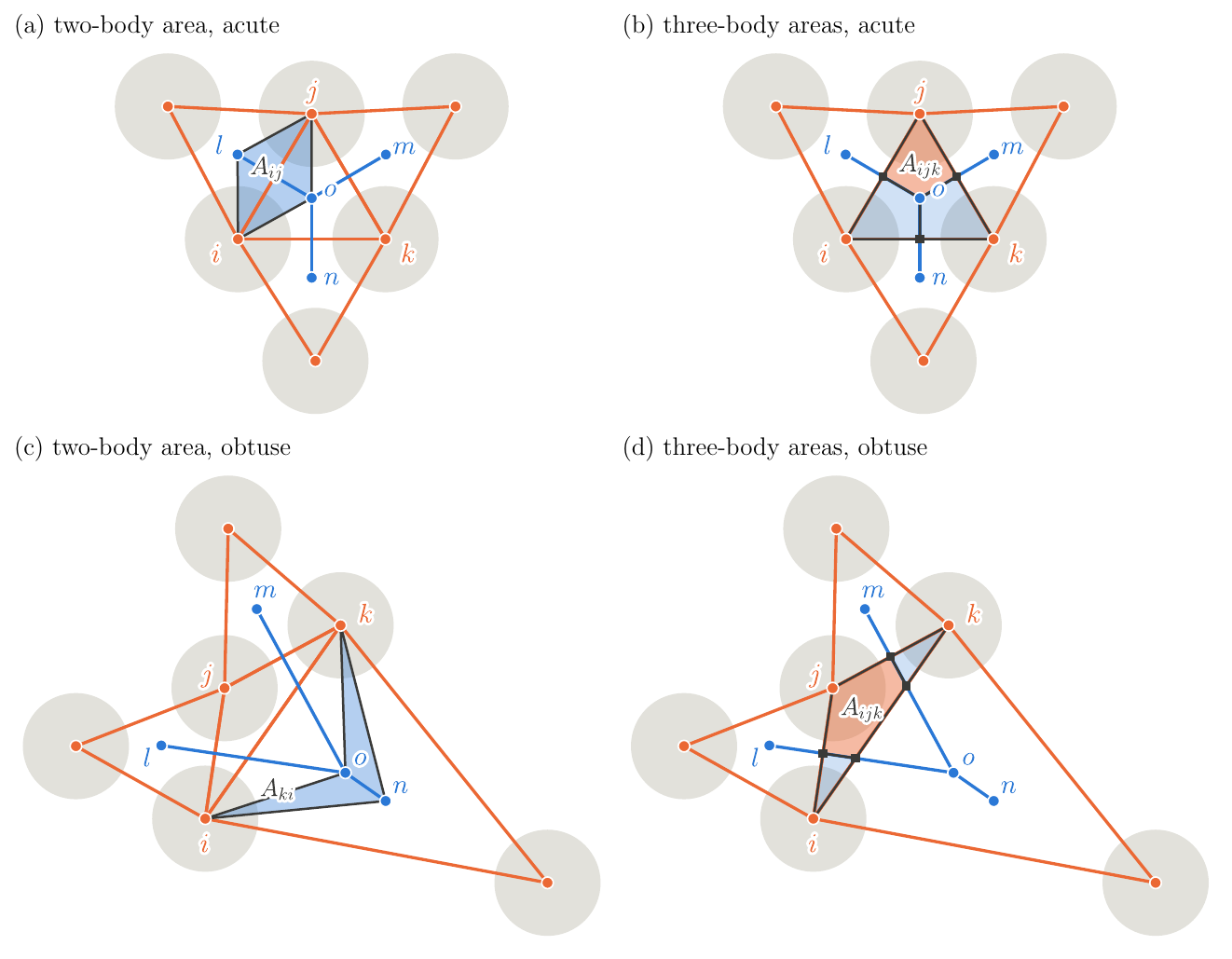}
\caption{Areas of influence of the dual network for an acute Delaunay triangle $(i,j,k)$ (a,b) and a triangle obtuse at $j$ (c,d). The inclusion network is shown in orange, the matrix network in blue, and the inclusions in gray; $o$ is the circumcenter of $(i,j,k)$, and $l$, $m$, and $n$ are the circumcenters of the triangles across its edges $(i,j)$, $(j,k)$, and $(k,i)$, respectively. (a) The two-body area of influence $A_{ij}$ of link $(i,j)$, whose diagonals are the Delaunay link and the dual Voronoi edge; the two matrix nodes flanking the link, denoted $(l,m)$ in Eq.~(\ref{eq:link_area}), are here $o$ and $l$. (b) The three-body areas of influence, which tile the triangle; the area $A_{ijk}$ of corner $j$ is bounded by $\mathbf{x}_j$, the midpoints of the two adjacent edges (squares), and $\mathbf{x}_o$. (c) For an obtuse triangle, $o$ lies outside the triangle, and the area of influence $A_{ki}$ of the link opposite the obtuse angle is dart-shaped. (d) The three-body areas of influence of an obtuse triangle are the Voronoi cells of its vertices clipped to the triangle: a pentagon at the obtuse corner and triangles at the two acute corners.}
\label{fig:tiling_schematic}
\end{figure}

Both networks are elastic, carrying their own two-body (stretching) and three-body (bending) spring interactions, with stiffnesses $k_{ij}^\mathrm{i}, w_{ijk}^\mathrm{i}$ for the inclusion network and $k_{ij}^\mathrm{m}, w_{ijk}^\mathrm{m}$ for the matrix network. Each pair of connecting inclusion-network nodes $(i,j)$ has a companion pair of connecting matrix-network nodes $(l,m)$ --- the circumcenters of the two Delaunay triangles sharing edge $(i,j)$ --- with which it shares a quadrilateral \textit{area of influence} with vertices $\mathbf{x}_i$, $\mathbf{x}_l$, $\mathbf{x}_j$, and $\mathbf{x}_m$ (Figure~\ref{fig:tiling_schematic}(a)); either $(i,j)$ or $(l,m)$ is sufficient to identify the quadrilateral. Its diagonals are the Delaunay link $\mathbf{x}_{ij}$ and the Voronoi edge $\mathbf{x}_{lm}$, such that its area is
\begin{equation}
\label{eq:link_area}
A_{ij}=A_{lm}=\frac{1}{2}\left\lvert\mathbf{x}_{ij}\times\mathbf{x}_{lm}\right\rvert.
\end{equation}
The Voronoi edge lies on the perpendicular bisector of $(i,j)$, at a distance $\ell_{ij}/2\geq R$ from either inclusion center, and each inclusion lies entirely within its own Voronoi cell. Each of the two inclusions therefore contributes a circular sector to the quadrilateral (shaded in Figure~\ref{fig:tiling_schematic}(a)), and the inclusion area fraction of the link reads
\begin{equation}
\label{eq:link_area_fraction}
\phi_{ij}=\frac{\left(\theta_i^{lm}+\theta_j^{lm}\right)R^2}{2A_{ij}},
\end{equation}
where $\theta_i^{lm}$ is the angle subtended at $\mathbf{x}_i$ by $\mathbf{x}_l$ and $\mathbf{x}_m$. We assume that the two-body spring stiffnesses of both networks are only functions of the local inclusion area fractions $\phi_{ij}$. Similarly, each node triplet of the inclusion network defining a Delaunay triangle $(i,j,k)$ has a corresponding matrix node $o$, located at the circumcenter of $(i,j,k)$, and a corresponding node triplet $(l,m,n)$ in the matrix network --- the circumcenters of the Delaunay triangles that share edges with $(i,j)$, $(j,k)$, and $(k,i)$, respectively --- each of which connects to $o$. Put another way, for an acute triangle, the edges $o$-$l$, $o$-$m$, and $o$-$n$ of the matrix network intersect the edges of $(i,j,k)$ at their midpoints. Thus, each triangle is segmented into three quadrilateral sub-areas, one per corner (Figure~\ref{fig:tiling_schematic}(b)). The sub-area of corner $j$ has vertices $\mathbf{x}_j$, $(\mathbf{x}_i+\mathbf{x}_j)/2$, $\mathbf{x}_o$, and $(\mathbf{x}_j+\mathbf{x}_k)/2$, and is shared with the matrix triplet $(l,o,m)$. Further, it has diagonals $\mathbf{x}_{jo}$ and $\mathbf{x}_{ik}/2$, such that
\begin{equation}
\label{eq:corner_area}
A_{ijk}=A_{lom}=\frac{1}{4}\left\lvert\mathbf{x}_{jo}\times\mathbf{x}_{ik}\right\rvert,
\end{equation}
with $A_{jki}=A_{mon}$ and $A_{kij}=A_{nol}$ defined analogously. Each sub-area contains a circular sector of inclusion $j$ spanning the interior angle $\theta_{ijk}^0$ of the triangle at $\mathbf{x}_j$, so that $\phi_{ijk}=\theta_{ijk}^0R^2/(2A_{ijk})$, with $\phi_{jki}$ and $\phi_{kij}$ defined analogously. This allows us to define the bending stiffnesses $w_{ijk}^\mathrm{i}(\phi_{ijk})$ and $w_{ijk}^\mathrm{m}(\phi_{ijk})$ for any inclusion network triplet, where we choose by convention to have the central index denote the central node of the three-body interactions.

For acute Delaunay triangles, the circumcenter $o$ (Voronoi node) lies inside $(i,j,k)$ and the areas of influence defined above are unambiguous. Disorder, however, produces obtuse triangles, whose circumcenter falls outside the triangle, beyond the edge opposite the obtuse angle~\citep{okabe2000spatial}; the matrix edge connecting $o$ to the circumcenter of the neighboring triangle across that edge then no longer intersects it. The two-body definitions carry over unchanged: When $(i,j)$ is opposite an obtuse angle, both circumcenters $l$ and $m$ lie on the same side of the link and the quadrilateral becomes non-convex (dart-shaped, Figure~\ref{fig:tiling_schematic}(c)), but Eqs.~(\ref{eq:link_area}) and (\ref{eq:link_area_fraction}) remain exact and the quadrilaterals continue to tile the domain. The corner quadrilaterals of the three-body interactions, however, no longer partition an obtuse triangle; they overlap and cover up to twice its area. We therefore define the area of influence of corner $j$ as its Voronoi cell clipped to the Delaunay triangle, i.e., the set of points in $(i,j,k)$ closer to $\mathbf{x}_j$ than to $\mathbf{x}_i$ or $\mathbf{x}_k$. For acute triangles, this cell coincides with the corner quadrilateral. For obtuse triangles, the cell of the obtuse corner is a pentagon and the cells of the two acute corners are triangles (Figure~\ref{fig:tiling_schematic}(d)), and the three cells again tile $(i,j,k)$ exactly. In obtuse triangles, $A_{ijk}$ and $\phi_{ijk}$ are therefore computed from the clipped cells and their intersection with the inclusions, and each three-body interaction of the matrix network inherits the area and area fraction of its dual corner in the inclusion network.

\subsection{Elastic energy and force balance of the dual-networks}

\label{sub-sec:elastic-energy-and-force-balance}

The elastic free energy of the composite is estimated by summing the potential energies of the two-body and three-body interactions of both networks~\citep{kantor1984elastic,sahimi1993mechanics,ostoja2002lattice},
\begin{equation}
\label{eq:elastic_free_energy}
\psi = \psi^\mathrm{i} + \psi^\mathrm{m}, \qquad
\psi^\mathrm{i} = \sum_{\langle i,j\rangle} U_{ij}^\mathrm{i} + \sum_{\langle i,j,k\rangle} W_{ijk}^\mathrm{i}, \qquad
\psi^\mathrm{m} = \sum_{\langle l,m\rangle} U_{lm}^\mathrm{m} + \sum_{\langle l,o,m\rangle} W_{lom}^\mathrm{m}.
\end{equation}
Above, $\langle i,j\rangle$ runs over all Delaunay links and $\langle i,j,k\rangle$ over all corners of all Delaunay triangles --- that is, over the three angles of each triangle, with the central index $j$ denoting the vertex of the angle. Likewise, $\langle l,m\rangle$ runs over all Voronoi edges and $\langle l,o,m\rangle$ over the three angles at each matrix node $o$. Each interaction is thus associated with exactly one of the areas of influence defined in the previous subsection, which tile the domain, $\sum_{\langle i,j\rangle}A_{ij}=\sum_{\langle i,j,k\rangle}A_{ijk}=|\mathcal{B}|$.

We restrict our attention to small displacements $\mathbf{u}$ about the undeformed configuration and choose harmonic potentials for both types of interaction, weighted by their areas of influence,
\begin{equation}
\label{eq:two_body_energy}
U_{ij} = \frac{1}{2}k_{ij}A_{ij}\,\epsilon_{ij}^2, \qquad
W_{ijk} = \frac{1}{2}w_{ijk}A_{ijk}\,\Delta\theta_{ijk}^2,
\end{equation}
written here for the inclusion network (the matrix-network potentials $U_{lm}^\mathrm{m}$ and $W_{lom}^\mathrm{m}$ take the same form with stiffnesses $k^\mathrm{m}$ and $w^\mathrm{m}$ and the shared areas $A_{lm}=A_{ij}$ and $A_{lom}=A_{ijk}$). Because the energies are weighted by area, the stretching and bending stiffnesses $k_{ij}(\phi_{ij})$ and $w_{ijk}(\phi_{ijk})$ (when dimensionalized) carry dimensions of stress and depend only on the local inclusion area fractions; their calibration against homogenization theory is detailed in Section~\ref{sec:stiffness_constants}. The linearized stretch of the two-body spring connecting nodes $i$ and $j$ is
\begin{equation}
\label{eq:bond_strain}
\epsilon_{ij} = \frac{\mathbf{u}_{ij}\cdot\mathbf{n}_{ij}}{\ell_{ij}},
\end{equation}
where $\mathbf{u}_{ij}=\mathbf{u}_j-\mathbf{u}_i$, $\ell_{ij}$ is the undeformed length of the link, and $\mathbf{n}_{ij}=\mathbf{x}_{ij}/\ell_{ij}$ is the unit vector pointing from node $i$ to node $j$. The linearized change of the angle $\theta_{ijk}$ between $\mathbf{n}_{ji}$ and $\mathbf{n}_{jk}$ is the difference between the rigid rotations of its two links,
\begin{equation}
\label{eq:angle_change}
\Delta\theta_{ijk} = \theta_{ijk}-\theta_{ijk}^0 = \left(\mathbf{n}_{ji}\times\frac{\mathbf{u}_{ji}}{\ell_{ji}} - \mathbf{n}_{jk}\times\frac{\mathbf{u}_{jk}}{\ell_{jk}}\right)\cdot\mathbf{e}_3,
\end{equation}
where $\theta_{ijk}^0$ is the undeformed angle. We note that the sign convention is immaterial, since only $\Delta\theta_{ijk}^2$ enters the energy. Both $\epsilon_{ij}$ and $\Delta\theta_{ijk}$ are linear in the nodal displacements. The gradients $\partial\epsilon_{ij}/\partial\mathbf{u}_p$ and $\partial\Delta\theta_{ijk}/\partial\mathbf{u}_p$ with respect to the displacement of any of the participating nodes $p$ produce constant vectors and are derived in Appendix \ref{app:math_derivations}. The free energy in (\ref{eq:elastic_free_energy}) is therefore a quadratic function of the nodal displacements.

The two networks are not independent. Each inclusion node $i$ lies inside its own Voronoi cell --- a convex polygon whose vertices are the matrix nodes $o\in\mathcal{T}_i$ at the circumcenters of the Delaunay triangles sharing vertex $i$. We tether the inclusion node to this cell, such that it moves as the interpolation of the displacements of the cell vertices,
\begin{equation}
\label{eq:tether}
\mathbf{u}_i = \sum_{o\in\mathcal{T}_i}\lambda_{io}\,\mathbf{u}_o,
\end{equation}
which we refer to as a \textit{cage tether}. The weights $\lambda_{io}$ are the mean-value coordinates of $\mathbf{x}_i$ in the cell~\citep{floater2003mean}. To expound, with the vertices of the cell ordered counterclockwise around $\mathbf{x}_i$, and $o^-$ and $o^+$ denoting the predecessor and successor of vertex $o$,
\begin{equation}
\label{eq:mean_value_coordinates}
\lambda_{io}=\frac{\omega_{io}}{\sum_{o'\in\mathcal{T}_i}\omega_{io'}}, \qquad
\omega_{io}=\frac{\tan\left(\alpha_{o^-}/2\right)+\tan\left(\alpha_{o}/2\right)}{\left\lvert\mathbf{x}_o-\mathbf{x}_i\right\rvert},
\end{equation}
where $\alpha_o$ is the angle subtended at $\mathbf{x}_i$ by $\mathbf{x}_o$ and $\mathbf{x}_{o^+}$, evaluated in the undeformed configuration. Since $\mathbf{x}_i$ lies inside the convex cell, the weights are positive and sum to one, and they reproduce linear fields exactly, $\sum_{o\in\mathcal{T}_i}\lambda_{io}\mathbf{x}_o=\mathbf{x}_i$~\citep{floater2003mean}. The inclusion network therefore adds no independent degrees of freedom: Through Eq.~(\ref{eq:tether}), $\psi$ becomes a quadratic function of the displacements of the matrix nodes alone, which outnumber the inclusion nodes about two to one. The tether itself stores no energy.

The force acting on each node follows from the work-conjugate relation $\mathbf{f}_p=-\partial\psi/\partial\mathbf{u}_p$. For an inclusion node $i$ of the inclusion network,
\begin{equation}
\label{eq:node_force}
\mathbf{f}_i^\mathrm{i} = -\frac{\partial\psi^\mathrm{i}}{\partial\mathbf{u}_i}
= -\sum_{j\in\mathcal{N}_i} k_{ij}A_{ij}\,\epsilon_{ij}\frac{\partial\epsilon_{ij}}{\partial\mathbf{u}_i}
- \sum_{\langle p,q,r\rangle\ni i} w_{pqr}A_{pqr}\,\Delta\theta_{pqr}\frac{\partial\Delta\theta_{pqr}}{\partial\mathbf{u}_i},
\end{equation}
where $\mathcal{N}_i$ is the set of nodes linked to $i$ and the second sum runs over every angle in which node $i$ participates, either as the central node or as one of the two outer nodes. The force $\mathbf{f}_o^\mathrm{m}=-\partial\psi^\mathrm{m}/\partial\mathbf{u}_o$ on a matrix node $o$ takes the same form, with the matrix-network springs and angles. Since the inclusion nodes are tethered, the force they experience is transmitted to the vertices of their Voronoi cells, and the total force acting on matrix node $o$ is
\begin{equation}
\label{eq:node_force_total}
\mathbf{f}_o = -\frac{\mathrm{d}\psi}{\mathrm{d}\mathbf{u}_o} = \mathbf{f}_o^\mathrm{m} + \sum_{i\in\mathcal{V}_o}\lambda_{io}\,\mathbf{f}_i^\mathrm{i},
\end{equation}
where $\mathcal{V}_o$ is the set of the three inclusion nodes whose Voronoi cells share vertex $o$, i.e., the vertices of the Delaunay triangle of which $o$ is the circumcenter. The coupling between the two networks is two-way: the displacements entering Eq.~(\ref{eq:node_force}) are themselves those of the tether, $\mathbf{u}_j=\sum_{o\in\mathcal{T}_j}\lambda_{jo}\mathbf{u}_o$, so that $\mathbf{f}_i^\mathrm{i}$ depends on the displacements of the matrix nodes that cage $i$ and its neighbors, and Eq.~(\ref{eq:node_force_total}) returns this force to the same matrix nodes. The force $\mathbf{f}_i^\mathrm{i}$ on an individual inclusion node therefore, in general, does not vanish at equilibrium. Instead, it is balanced, through the tether, by the matrix nodes of its cage. Eq.~(\ref{eq:node_force_total}), written for every matrix node, is the system of equations that governs the dual network.

The macroscopic deformation is imposed through periodic boundary conditions on the unit cell. The displacement of every node $p$, of either network, is decomposed into an affine part prescribed by the macroscopic strain $\mathbf{E}$ and a periodic fluctuation,
\begin{equation}
\label{eq:affine_decomposition}
\mathbf{u}_p = \mathbf{E}\cdot\mathbf{x}_p + \delta\mathbf{u}_p,
\end{equation}
with links that cross the boundary of the unit cell connecting periodic images of their nodes. The tether in Eq.~(\ref{eq:tether}) thus is applied to the fluctuations $\delta\mathbf{u}$. Since the mean-value coordinates reproduce linear fields exactly, the affine parts already satisfy Eq.~(\ref{eq:tether}), and tethering the fluctuations is identical to tethering the total displacements for any macroscopic strain. Finally, the equilibrium configuration minimizes $\psi$ with respect to the fluctuations of the matrix nodes, i.e., the total force on every matrix node vanishes,
\begin{equation}
\label{eq:force_balance}
\mathbf{f}_o = \mathbf{0}.
\end{equation}

Eq.~(\ref{eq:force_balance}) is the discrete, local counterpart of the momentum balance in Eq.~(\ref{eq:momentum_balance_cont}). Because $\psi$ is quadratic in the displacements, Eq.~(\ref{eq:force_balance}) is a sparse, symmetric linear system for the fluctuations of the matrix nodes, $\mathbb{K}\cdot\delta\mathbf{u}^\mathrm{m}=\mathbf{F}^\mathrm{aff}$, in which $\mathbb{K}$ is the stiffness matrix of the tethered dual network and $\mathbf{F}^\mathrm{aff}$ is the set of nodal forces produced by the affine displacement field. The construction of $\mathbb{K}$ and the solution procedure are detailed in Appendix~\ref{app:stiffness_matrix}.

\begin{comment}
\begin{figure}[pos=tbp]
\centering
\includegraphics[width = 0.4\linewidth]{Figures/fig-05.pdf}
\caption{Example of the tesselation and triangulation within a unit cell of our inclusion-matrix composite. Grey circles represent the rigid inclusions; red links represent the two-body interactions, i.e., the \textit{springs}, for the elastic interactions between the central and exterior nodes; green links represent the three-body interactions between two adjacent nodes on the perimeter of the unit cell with the central node. The blue network running between the inclusions represents the simplified pore network.}
\label{fig:unit_cell}
\end{figure}
\end{comment}

\subsection{Assigning the stiffness constants of the spring network}
\label{sec:stiffness_constants}

\begin{figure}[pos=tbp]
\centering
\includegraphics[width = 1\textwidth]{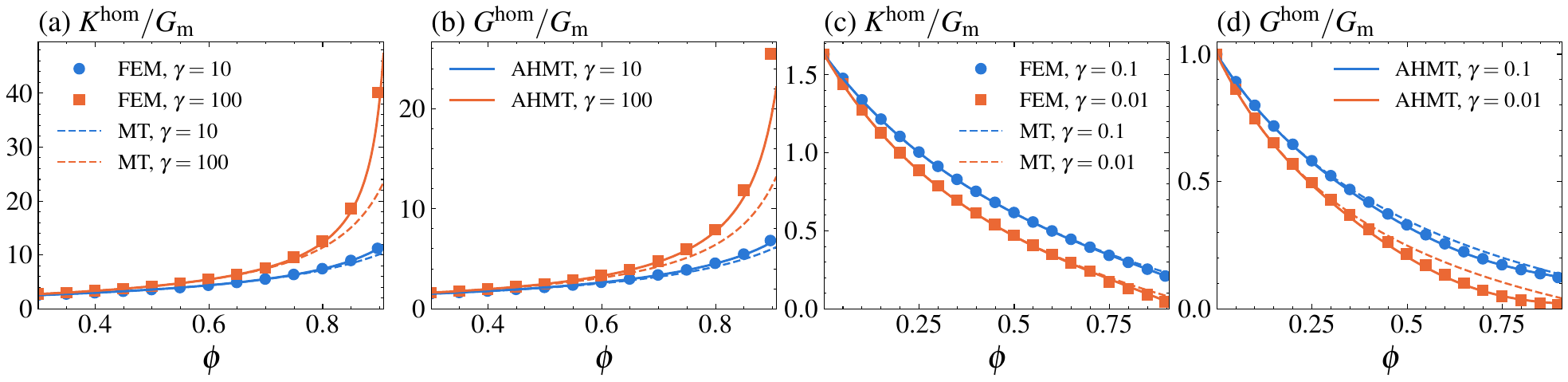}
\caption{Bulk modulus (a,c) and shear modulus (b,d) as a function of the inclusion area fraction, predicted by the Mori--Tanaka (MT, dashed) and asymptotic homogenization (AHMT, solid) schemes. In panels (a) and (b) the inclusion phase is stiffer than the matrix phase, $\gamma>1$; in panels (c) and (d) it is softer, $\gamma<1$. The markers are finite element (FEM) solutions for the ordered hexagonal array (Section~\ref{sec:homogenization_fem}). All curves and data correspond to $\beta=\alpha/\gamma=1.3$, the phase parameters used throughout this study, or equivalently $\nu_\mathrm{i}=\nu_\mathrm{m}\approx0.19$.}
\label{fig:homogenization_schemes}
\end{figure}

The stiffness constants $k_{ij}$ and $w_{ijk}$ of both networks are assigned from the homogenized moduli of a two-phase composite whose inclusion area fraction is the local area fraction of the corresponding area of influence, $\phi_{ij}$ or $\phi_{ijk}$. This assignment proceeds in three steps. First, a homogenization scheme provides the effective moduli of the composite as functions of the area fraction. Under disorder, the local area fractions span a far wider range than the global value $\phi$ and approach the hexagonal close-packing limit $\phi_\mathrm{c}=\pi/(2\sqrt{3})\approx 0.907$ wherever two inclusions nearly touch. A suitable scheme therefore must capture the divergent behavior as $\phi\to\phi_\mathrm{c}$ when $\gamma\in\{0,\infty\}$, which excludes the Mori--Tanaka scheme on its own, since its estimates remain finite at close packing and only diverge as $\phi\to 1$. We therefore use the asymptotic homogenization method (AHMT) for a periodic hexagonal array of fibers~\citep{bravo2012unified}, which satisfies this requirement and is exact for the ordered reference microstructure of our networks. Second, we assess both schemes against finite element data for the hexagonal array (Section~\ref{sec:homogenization_fem}). Third, each homogenized modulus is partitioned between the inclusion and matrix networks, and the spring constants of each network are calibrated such that an ordered unit cell reproduces its share (Section~\ref{sec:spring_constants}).

Throughout, all moduli are normalized by $G_\mathrm{m}$, and $\tilde{K}^\mathrm{hom}$ and $\tilde{G}^\mathrm{hom}$ denote the in-plane (plane-strain) bulk and shear moduli of the composite, as calculated by the respective homogenization scheme. The in-plane bulk moduli of the two phases are
\begin{equation}
\label{eq:phase_inplane_bulk}
\kappa_\mathrm{m} = \beta + \frac{1}{3}, \qquad \kappa_\mathrm{i} = \alpha + \frac{\gamma}{3},
\end{equation}
and their shear moduli are $1$ and $\gamma$, respectively. The Mori--Tanaka (MT) estimates of the two moduli for aligned cylindrical inclusions read~\citep{benveniste1987new,tandon1984effect,ortega2011homogenization}
\begin{subequations}
\label{eq:Mori_Tanaka}
\begin{align}
\label{eq:Mori_Tanaka_Bulk}
\tilde{K}^\mathrm{hom}_\mathrm{MT}(\phi) &= \frac{(4+3\beta)(3+3\alpha+\gamma)}{3\left[3+3\alpha+\gamma+\phi-(3\alpha-3\beta+\gamma)\phi\right]} - 1, \\
\label{eq:Mori_Tanaka_Shear}
\tilde{G}^\mathrm{hom}_\mathrm{MT}(\phi) &= \frac{1-\phi+\gamma(7+\phi)+3\beta\left[1+\gamma-(1-\gamma)\phi\right]}{1+3\beta+7\gamma+3\beta\gamma+(7+3\beta)(1-\gamma)\phi},
\end{align}
\end{subequations}
which reduce to $\kappa_\mathrm{m}$ and $1$ for $\phi=0$, and to $\kappa_\mathrm{i}$ and $\gamma$ for $\phi=1$. Their derivation from Eshelby's solution and their partition between the phases are given in the Supplementary Material (Section~S1).

The AHMT scheme of \citet{bravo2012unified} gives the transverse moduli of a periodic hexagonal array of circular fibers by two-scale asymptotic homogenization as a series in the normalized fiber radius $\rho=R/\ell$, which we truncate at second order (Appendix~\ref{sec:AHMT}). Its first-order truncation contains no lattice sums and coincides with the Mori--Tanaka estimate of the bulk modulus, so that the hexagonal arrangement enters the bulk modulus only through the second-order term, which scales with $\rho^{12}\propto\phi^6$. $\tilde{K}^\mathrm{hom}_\mathrm{AHMT}$ therefore departs from $\tilde{K}^\mathrm{hom}_\mathrm{MT}$ only as the fibers approach contact (by $0.05\%$ at $\phi=0.5$ and $13\%$ at close packing for $\gamma=10$, and by $0.08\%$ and $101\%$, respectively, for $\gamma=100$). In shear, by contrast, the arrangement enters already at first order, through a term proportional to $\phi$, and $\tilde{G}^\mathrm{hom}_\mathrm{AHMT}$ departs more strongly from the Mori--Tanaka estimate prior to contact (by $1.8\%$ at $\phi=0.5$ and $12\%$ at close packing for $\gamma=10$, and by $3.0\%$ and $67\%$, respectively, for $\gamma=100$).

\subsubsection{Comparison with finite element data}
\label{sec:homogenization_fem}

Figure~\ref{fig:homogenization_schemes} compares the MT and AHMT estimates with finite element (FEM) solutions for the ordered hexagonal array, computed with the same unstructured meshes, MOOSE solver, and phase parameters to be discussed in Section~\ref{sec:fem_stress_comparison}. For the current evaluation of the homogenization schemes, the FEM solves are performed on a small periodic cell with 16 inclusions at area fractions $\phi=0.05$ to $0.90$. The bulk and shear moduli, computed with prescribed periodic boundary conditions, are independent of the cell size. We quantify the agreement by the root-mean-square relative deviation of each scheme from the FEM data over $0\leq\phi\leq0.9$. Below $\phi=0.7$, both schemes reproduce the bulk modulus to within $1\%$ (root-mean-square) for all four stiffness ratios, whereas in shear the MT estimate deviates by up to $27\%$ (for $\gamma=0.01$) and the AHMT estimate by at most $3.6\%$. The schemes differ chiefly as the inclusions approach contact, where it is well known that the MT scheme is unable to predict percolation of the inclusion phase for area fractions $\phi<1$ \citep{dormieux2006microporomechanics}. Over the full range, the AHMT deviates by $0.5\%$ and $2.9\%$ in bulk and by $1.1\%$ and $6.3\%$ in shear for stiff inclusions ($\gamma=10$ and $100$), against $3.1\%$, $11.9\%$, $5.0\%$ and $15.4\%$ for the MT scheme, and by $0.5\%$ and $5.4\%$ in bulk and $1.4\%$ and $9.3\%$ in shear for compliant inclusions ($\gamma=0.1$ and $0.01$), against $3.2\%$, $23.1\%$, $8.7\%$ and $75.4\%$. The remaining AHMT deviations are confined to the most extreme stiffness ratios. For $\gamma=100$, strong differences between the AHMT scheme and the FEM simulations appear only for $\phi\geq0.85$, where the truncated series underestimates the steep stiffening near contact; the scheme underestimates the bulk modulus and shear modulus of the FEM simulations by $11.5\%$ and $26\%$, respectively, at $\phi=0.9$. For $\gamma=0.01$, the AHMT overestimates the bulk modulus by $10$--$13\%$ for $\phi\geq0.75$; it underestimates the shear modulus by up to $6\%$ at intermediate area fractions and overestimates it by up to $29\%$ near close packing. Overall, Figure~\ref{fig:homogenization_schemes} demonstrates that the AHMT describes the ordered array accurately for both stiff and compliant inclusions, and far better than the MT scheme as the inclusions approach contact.

\subsubsection{Partition between the networks and assignment of the spring constants}
\label{sec:spring_constants}

Each homogenized modulus is shared between the two networks according to the strain-concentration (Hill) decomposition~\citep{zaoui2002continuum} of the homogenized stiffness, $\mathbb{C}^\mathrm{hom}=\phi\,\mathbf{c}_\mathrm{i}:\mathbb{A}_\mathrm{i}+(1-\phi)\,\mathbf{c}_\mathrm{m}:\mathbb{A}_\mathrm{m}$, in which the first term is the contribution of the inclusion phase and the second that of the matrix phase. For a two-phase composite with isotropic phases, the average strain concentration tensors are fully determined by $\mathbb{C}^\mathrm{hom}$ through the condition $\phi\mathbb{A}_\mathrm{i}+(1-\phi)\mathbb{A}_\mathrm{m}=\mathbb{I}$, and the bulk and shear contributions decouple. The contributions of the two phases to the homogenized moduli then read
\begin{subequations}
\label{eq:Hill_split}
\begin{align}
\tilde{K}^\mathrm{hom}_\mathrm{i} &= \kappa_\mathrm{i}\,\frac{\tilde{K}^\mathrm{hom}-\kappa_\mathrm{m}}{\kappa_\mathrm{i}-\kappa_\mathrm{m}}, &
\tilde{K}^\mathrm{hom}_\mathrm{m} &= \kappa_\mathrm{m}\,\frac{\kappa_\mathrm{i}-\tilde{K}^\mathrm{hom}}{\kappa_\mathrm{i}-\kappa_\mathrm{m}}, \\
\tilde{G}^\mathrm{hom}_\mathrm{i} &= \gamma\,\frac{\tilde{G}^\mathrm{hom}-1}{\gamma-1}, &
\tilde{G}^\mathrm{hom}_\mathrm{m} &= \frac{\gamma-\tilde{G}^\mathrm{hom}}{\gamma-1},
\end{align}
\end{subequations}
which sum to $\tilde{K}^\mathrm{hom}$ and $\tilde{G}^\mathrm{hom}$ exactly and reduce to $\phi\kappa$, $(1-\phi)\kappa$, $\phi\gamma$, and $(1-\phi)\gamma$ in the limit of identical phases, where $\kappa=\kappa_\mathrm{i}=\kappa_\mathrm{m}$. The decomposition requires only the effective moduli, so it applies to the AHMT estimates without free parameters. In the DENM, the inclusion network (the Delaunay network) carries the inclusion-phase contributions and the matrix network (the Voronoi network) carries the matrix-phase contributions.

The spring constants follow from requiring that an ordered unit cell of each network, deformed as it deforms within the tethered dual network, stores the same elastic energy as the homogenized continuum it represents. On the ordered lattice, the volumetric strain deforms both networks affinely: It stretches every two-body spring equally and activates none of the three-body interactions, which fixes the stretching stiffnesses. Under simple shear, the inclusion nodes, held by the cage tether at the centers of their hexagonal cells, still follow the affine deformation, and both the two-body and three-body interactions of the inclusion network contribute to its shear stiffness, which fixes the bending stiffnesses of the inclusion network. Accordingly, we use the deformation modes of the ordered lattice to assign the spring stiffnesses of the inclusion network:
\begin{equation}
\label{eq:spring_constants}
k_{ij}^\mathrm{i} = 4\tilde{K}^\mathrm{hom}_\mathrm{i}(\phi_{ij}), \qquad
w_{ijk}^\mathrm{i} = \frac{4}{3}\left[2\tilde{G}^\mathrm{hom}_\mathrm{i}(\phi_{ijk}) - \tilde{K}^\mathrm{hom}_\mathrm{i}(\phi_{ijk})\right].
\end{equation}

An ordered matrix network, by contrast, is a honeycomb with a count of two nodes per Voronoi cell. Under simple shear the forces on the two sublattices of nodes do not balance their affine positions, and the two sublattices translate rigidly relative to each other. With the translation of the matrix nodes free to displace non-affinely, the network minimizes its energy by trading one mechanism against the other. A translation that relieves the stretching of the links rotates them and changes the angles between them, at a cost in bending energy, and vice versa. At the energy minimum the shear load passes through the stretching and the bending in turn, like two springs in series, so that their compliances add and the softer of the two controls the response. The relaxed shear modulus of the ordered honeycomb is then
\begin{equation}
\label{eq:honeycomb_shear}
\frac{1}{\tilde{G}^\mathrm{hom}_\mathrm{m}} = \frac{2}{k^\mathrm{m}} + \frac{2}{3w^\mathrm{m}},
\end{equation}
independent of the area fraction. Requiring Eq.~(\ref{eq:honeycomb_shear}) to return the matrix-phase contribution $\tilde{G}^\mathrm{hom}_\mathrm{m}$ with $k^\mathrm{m}=4\tilde{K}^\mathrm{hom}_\mathrm{m}$ yields
\begin{equation}
\label{eq:spring_constants_matrix}
k_{lm}^\mathrm{m} = 4\tilde{K}^\mathrm{hom}_\mathrm{m}(\phi_{ij}), \qquad
w_{lom}^\mathrm{m} = \frac{4\tilde{K}^\mathrm{hom}_\mathrm{m}(\phi_{ijk})\,\tilde{G}^\mathrm{hom}_\mathrm{m}(\phi_{ijk})}{3\left[2\tilde{K}^\mathrm{hom}_\mathrm{m}(\phi_{ijk}) - \tilde{G}^\mathrm{hom}_\mathrm{m}(\phi_{ijk})\right]},
\end{equation}
evaluated at the area fractions of the shared areas of influence, $\phi_{ijk}$. Since the contributions of the two networks sum to the homogenized moduli, the tethered dual network reproduces $\tilde{K}^\mathrm{hom}(\phi)$ and $\tilde{G}^\mathrm{hom}(\phi)$ of the chosen scheme on the ordered lattice, where every area of influence has $\phi_{ij}=\phi_{ijk}=\phi$. The matrix bending stiffness in Eq.~(\ref{eq:spring_constants_matrix}) is positive whenever $\tilde{G}^\mathrm{hom}_\mathrm{m}<2\tilde{K}^\mathrm{hom}_\mathrm{m}$, which holds for all the AHMT contributions considered here. The inclusion bending stiffness in Eq.~(\ref{eq:spring_constants}) is negative wherever $2\tilde{G}^\mathrm{hom}_\mathrm{i}<\tilde{K}^\mathrm{hom}_\mathrm{i}$, which occurs here only for the stiffest inclusions within about $1\%$ of close packing ($\gamma=100$, $\phi\geq0.90$) for the chosen values of $\alpha=1.3\gamma$, and $\beta=1.3$. The three-body interactions then soften rather than stiffen the inclusion network in shear, which is admissible so long as the stiffness matrix $\mathbb{K}$ remains positive definite.

\section{Results}
\label{sec:results}
\subsection{Localizing stress and strain back into the microstructure}
\label{sec:localization}

\begin{figure}[pos=tbp]
\centering
\includegraphics[width=\linewidth]{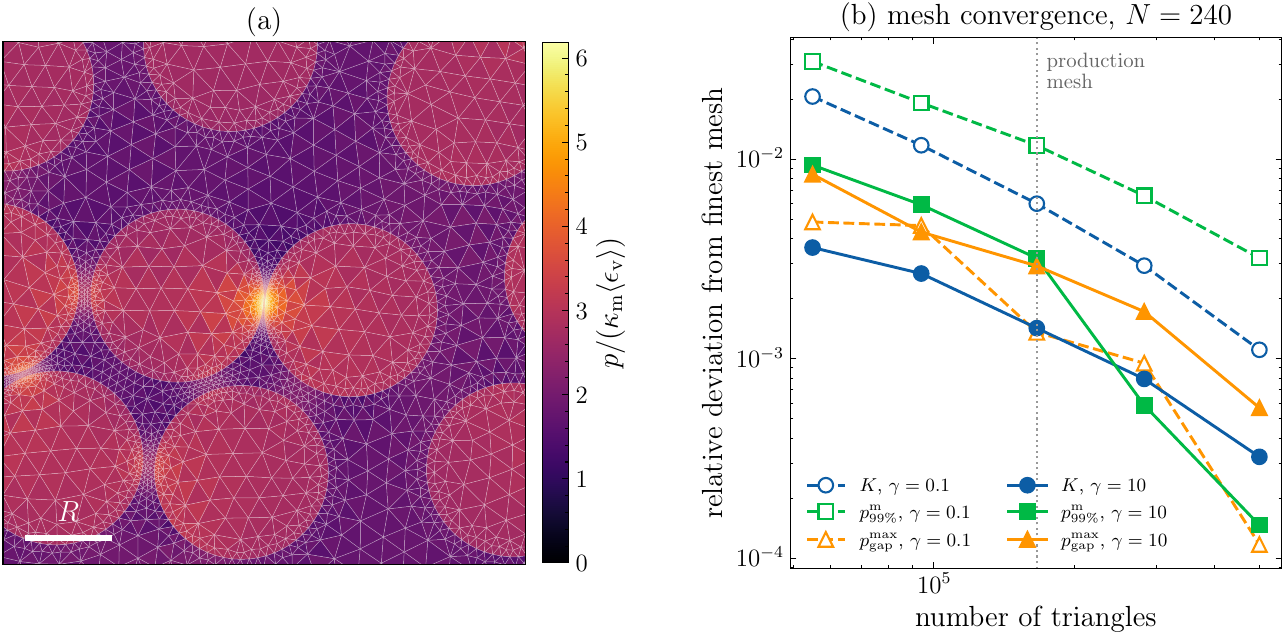}
\caption{FEM discretization. (a) A close-up \rev{view} of the interface-conforming triangular FEM mesh (white edges), colored by the element mean stress under volumetric strain, for stiff inclusions ($\gamma=10$) in a disordered uncorrelated microstructure with $\phi=0.5$ (corresponds to the microstructure of Figure~\ref{fig:fem_network_stress}). The window, six inclusion radii wide, is centered on the narrowest gap between two inclusions; the mesh is refined at the inclusion boundaries and most strongly in the narrow gaps, where the stress concentrates. (b) Mesh convergence study performed on a highly disordered microstructure with $N=240$ inclusions. Curves are shown for the relative deviation from the finest of six meshes for the effective bulk modulus $K$, the area-weighted 99th percentile of the matrix mean stress $p^\mathrm{m}_{99\%}$, and the largest mean stress in the narrowest gap $p^\mathrm{max}_\mathrm{gap}$, for $\gamma=0.1$ (open) and $\gamma=10$ (filled). At the production mesh (dotted line), all three values are within $1.2\%$ of the finest mesh.}
\label{fig:fem_mesh_closeup}
\end{figure}

Once the displacements are known, the stress carried by the two networks can be mapped back onto the microstructure, to obtain local stress fields in the sub-partitioned inclusions and matrix segments. These are area averages over the inclusion sectors and matrix segments, i.e., a coarse-grained, phase-partitioned estimate of the stress rather than a resolved continuum field; they do not enforce pointwise equilibrium or traction continuity at the phase interfaces. To do so, we use the virial definition of stress, in which the area averaged stress over a region is calculated from the sum, over the interactions within it, of the dyadic products of the interaction forces with their branch vectors~\citep{christoffersen1981micromechanical,admal2010unified}. The two-body spring connecting nodes $i$ and $j$ carries the axial force $k_{ij}A_{ij}\epsilon_{ij}/\ell_{ij}$ along $\mathbf{n}_{ij}$, so that its virial is
\begin{equation}
\label{eq:virial_two_body}
\mathbf{W}_{ij} = k_{ij}A_{ij}\,\epsilon_{ij}\,\mathbf{n}_{ij}\otimes\mathbf{n}_{ij} .
\end{equation}
The three-body interaction $\langle i,j,k\rangle$ exerts the forces $-w_{ijk}A_{ijk}\Delta\theta_{ijk}\,\partial\Delta\theta_{ijk}/\partial\mathbf{u}_p$ on its three nodes $p\in\{i,j,k\}$. Taking the central node $j$ as the reference point and using the gradients in Eq.~(\ref{eq:angle_gradient}), its virial is
\begin{equation}
\label{eq:virial_three_body}
\mathbf{W}_{ijk} = w_{ijk}A_{ijk}\,\Delta\theta_{ijk}\,\mathrm{sym}\left[\mathbf{n}_{ji}\otimes(\mathbf{Q}\cdot\mathbf{n}_{ji}) - \mathbf{n}_{jk}\otimes(\mathbf{Q}\cdot\mathbf{n}_{jk})\right],
\end{equation}
where $\mathrm{sym}[\cdot]$ denotes the symmetric part and $\mathbf{Q}=\mathbf{e}_2\otimes\mathbf{e}_1-\mathbf{e}_1\otimes\mathbf{e}_2$ is the rotation by $+\pi/2$ about $\mathbf{e}_3$, such that $\mathbf{Q}\cdot\mathbf{n}_{ji}$ is the in-plane unit vector perpendicular to the link (Eq.~(\ref{eq:Q_rotation}) in Appendix~\ref{app:math_derivations}). Since the bending forces act perpendicular to the links, $\mathbf{W}_{ijk}$ is traceless and the three-body interactions contribute to the localized deviatoric stress but not to the mean stress.

Each area of influence contains inclusion and matrix phases, partitioned by the local area fractions $\phi_{ij}$ or $\phi_{jik}$, and the virials of the two networks provide the composite stresses,
\begin{equation}
\label{eq:region_stress}
\boldsymbol{\sigma}_{ij} = \frac{\mathbf{W}_{ij}^\mathrm{i}+\mathbf{W}_{lm}^\mathrm{m}}{A_{ij}}, \qquad
\boldsymbol{\sigma}_{jik} = \frac{\mathbf{W}_{jik}^\mathrm{i}+\mathbf{W}_{lom}^\mathrm{m}}{A_{jik}},
\end{equation}
where the superscripts indicate that each virial is computed from its own network's interactions and stiffnesses. Since both families of regions tile the domain the total virial is preserved. 

The current study assesses the DENM's performance in modeling the effect of disorder on the mean stress and the shear stress distributions. We re-localize the homogenized composite virial stresses into the phase fractions of inclusion and matrix using the strain-concentration decomposition of Eq.~(\ref{eq:Hill_split}). For the mean stress $p=\frac{1}{2}\mathrm{tr}\,\boldsymbol{\sigma}$ of quadrilateral $(i,j)$, the stresses in the inclusion and matrix sub-phases are localized as
\begin{equation}
\label{eq:phase_split}
p_{ij}^\mathrm{i} = \frac{\tilde{K}^\mathrm{hom}_\mathrm{i}(\phi_{ij})}{\phi_{ij}\,\tilde{K}^\mathrm{hom}(\phi_{ij})}\,p_{ij}, \qquad
p_{ij}^\mathrm{m} = \frac{\tilde{K}^\mathrm{hom}_\mathrm{m}(\phi_{ij})}{(1-\phi_{ij})\,\tilde{K}^\mathrm{hom}(\phi_{ij})}\,p_{ij},
\end{equation}
respectively. Since three-body virials are traceless, bending interactions do not contribute to $p$. The shear stress in the quadrilaterals, $\sigma_{12,ij}$, and in the corner cells, $\sigma_{12,ijk}$, are split equivalently to Eq.~(\ref{eq:phase_split}) with $\tilde{G}^\mathrm{hom}_\mathrm{i}$, $\tilde{G}^\mathrm{hom}_\mathrm{m}$ and $\tilde{G}^\mathrm{hom}$ in place of the bulk moduli. Because any coordinate $\mathbf{x}$ is associated with one two-body quadrilateral $(i,j)$ and a three-body corner cell $\langle i',j',k' \rangle$, the phase-localized mean stress and shear stress are calculated using superposition,
\begin{subequations}
\begin{align}
\label{eq:phase_stress}
p^\mathrm{i}(\mathbf{x}) &= p_{ij}^\mathrm{i}, \qquad
\sigma_{12}^\mathrm{i}(\mathbf{x})  = \sigma_{12,ij}^\mathrm{i} + \sigma_{12,j'i'k'}^\mathrm{i},\\
\label{eq:phase_stress_matrix}
p^\mathrm{m}(\mathbf{x})  &= p_{ij}^\mathrm{m}, \qquad
\sigma_{12}^\mathrm{m}(\mathbf{x})  = \sigma_{12,ij}^\mathrm{m} + \sigma_{12,j'i'k'}^\mathrm{m},
\end{align}
\end{subequations}
and, since $\phi\,\boldsymbol{\sigma}^\mathrm{i}+(1-\phi)\,\boldsymbol{\sigma}^\mathrm{m}=\boldsymbol{\sigma}$, the phase stresses of each region recombine to the composite stress. 

Thus, within a Voronoi cell, the stress is piecewise continuous in each phase and is split into sectors defined by the local network topology. On the ordered lattice, where every area of influence has $\phi_{ij}=\phi_{jik}=\phi$ and the fluctuations vanish, the mean stresses under an isotropic strain $\langle\epsilon_\mathrm{v}\rangle$ are uniform and reduce to the phase-averaged mean stresses of the homogenization scheme, $p^\mathrm{i}=\tilde{K}^\mathrm{hom}_\mathrm{i}\langle\epsilon_\mathrm{v}\rangle/\phi$ and $p^\mathrm{m}=\tilde{K}^\mathrm{hom}_\mathrm{m}\langle\epsilon_\mathrm{v}\rangle/(1-\phi)$. Under disorder, the composite stresses vary from one sector to the next and reflect how the load is redistributed by the nonaffine fluctuations of the network. We note that the virial of an individual interaction depends on its orientation; the composite shear stress is not uniform even on the ordered lattice, where it alternates between the differently oriented links.

\begin{figure}[pos=tbp]
\centering
\includegraphics[width=\linewidth]{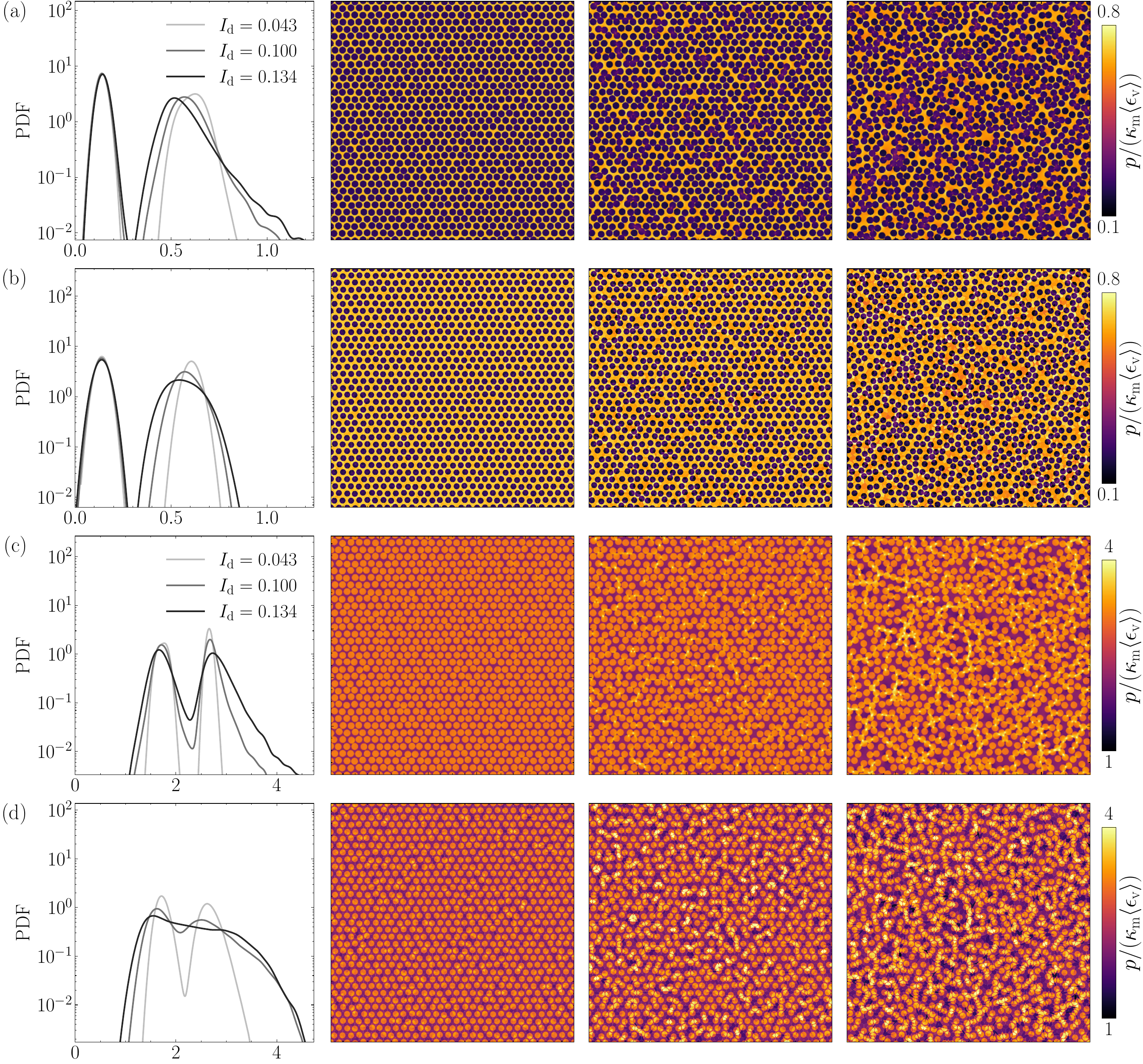}
\caption{Maps of the local mean stress $p$ for systems under prescribed volumetric strain for microstructures with $\phi=0.5$ evaluated at three levels of disorder, $I_\mathrm{d}$; panel rows (a, c) display the results from FEM simulations and (b, d) display the results from the DENM. Rows (a, b) and (c, d) correspond to compliant ($\gamma=0.1$) and stiff ($\gamma=10$) inclusions, respectively. The left panels show the area-weighted probability distributions of $p/(\kappa_\mathrm{m}\langle\epsilon_\mathrm{v}\rangle)$ over the domain. The PDFs are shown for the averages of three replicates of approximately the same disorder index $I_\mathrm{d}$ for the largest systems simulated ($N=2016$ for FEM and $N=4200$ for the DENM).}
\label{fig:fem_network_stress}
\end{figure}

\subsection{Comparison of the local stress fields with finite element simulations}
\label{sec:fem_stress_comparison}

To assess how faithfully the network's coarse-grained phase stresses capture the stress distribution, we compare its output to finite element (FEM) simulations of the continuum field for the same microstructures. Each \rev{realization} is discretized with an unstructured, interface-conforming mesh of linear triangles generated with gmsh~\citep{geuzaine2009gmsh}, refined at the inclusion boundaries and in the narrow gaps between neighboring inclusions. Gaps narrower than $0.01R$ are opened to $0.01R$ by trimming the radii of the two inclusions involved, which changes the inclusion area fraction by less than $0.1\%$. The plane-strain problems are solved with MOOSE~\citep{harbour2025moose} for the same phase moduli and the same unit strains as the network, and the FEM stresses are normalized in the same way as those of the network. The FEM solves under volumetric dilatation are fully periodic: The mean strain is imposed as a uniform eigenstrain on a periodic displacement fluctuation, with one node pinned to restrict rigid-body translation. Under simple shear, the FEM simulations prescribe the displacements of the top and bottom faces and impose periodicity in the horizontal direction. For display, the element stresses are averaged to the nodes separately within each phase, so that the stress jump across the interface is preserved. Figure~\ref{fig:fem_mesh_closeup}(a) shows a close-up of a mesh and of the element stresses around a narrow gap. A refinement study (Figure~\ref{fig:fem_mesh_closeup}(b)) confirms that the effective modulus, the distribution of the matrix stress and the stress peaks in the gaps are converged to within about $1\%$ for the chosen mesh resolution.

Figure~\ref{fig:fem_network_stress} compares the mean stress maps calculated with the DENM to FEM simulations for microstructures generated with uncorrelated disorder at a mean inclusion area fraction of $\phi=0.5$ loaded by a prescribed bulk volumetric expansion. In both the DENM and the FEM simulations, the distributions are bimodal, with one peak for each phase, and the network reproduces the partition of the load between the phases. At the largest disorder, the median mean stresses of the inclusions and of the matrix agree with the FEM to within $5\%$. For compliant inclusions ($\gamma=0.1$; a, b), the load is carried predominantly by the matrix phase and the inclusions are nearly unloaded. As $I_\mathrm{d}$ grows, the matrix peak broadens and shifts to lower stresses; both FEM and the DENM show that the matrix stress drops near aggregated regions of inclusions and concentrates in the open matrix between them. For $\gamma=10$ (c, d), the inclusions carry the load. With increasing disorder the FEM stress concentrates along the narrow matrix gaps between inclusions and forms thin chains that meander along regions of high $\phi_\ell$. In the network model, the most loaded inclusion sectors similarly face the narrowest gaps and line up into chains along the same inclusion-rich regions, and the largest inclusion stresses come close to those reported by the FEM simulations ($p/(\kappa_\mathrm{m}\langle\epsilon_\mathrm{v}\rangle)\approx4.6$ against $4.8$ at the $99.9^\mathrm{th}$ percentile for $\gamma=10$). Because the stresses of the most loaded inclusion sectors overlap the stress range of the matrix phase, the two peaks of the network-based stress distribution merge at the largest evaluated $I_\mathrm{d}$, while the FEM distribution remains bimodal; in the FEM simulations, the stress chains running through the matrix phase are highly localized. The lower tail of the stress distributions for the matrix phase agree closely between DENM and FEM ($1.1$ against $1.2$ at the $0.1^\mathrm{th}$ percentile for $\gamma=10$), but their upper tails are shorter as the Hill split in Eq.~(\ref{eq:phase_split}) does not resolve the concentration of stress in the narrowest matrix ligaments. For $\gamma=0.1$, the largest matrix stresses reach $0.8$ (DENM) against $1.4$ (FEM) at the $99.9^\mathrm{th}$ percentile. For comparison, the $\sigma_{12}$ distributions under macroscopically prescribed simple shear deformation for the continuum and network models are shown in Figure~S2 of the Supplementary Material (Section~S3). Under shear, the bimodal character of the stress localization diminishes for $\gamma=0.1$ and vanishes completely for $\gamma=10$. For ordered microstructures, the shear stress in the DENM observes stress peaks set by the orientation of the two- and three-body springs; nonetheless, the DENM is largely able to predict the trends of the FEM results, showing closer resemblance in distribution at high disorder as the springs sample a wider range of orientations. 

\begin{figure}[pos=tbp]
\centering
\includegraphics[width=\linewidth]{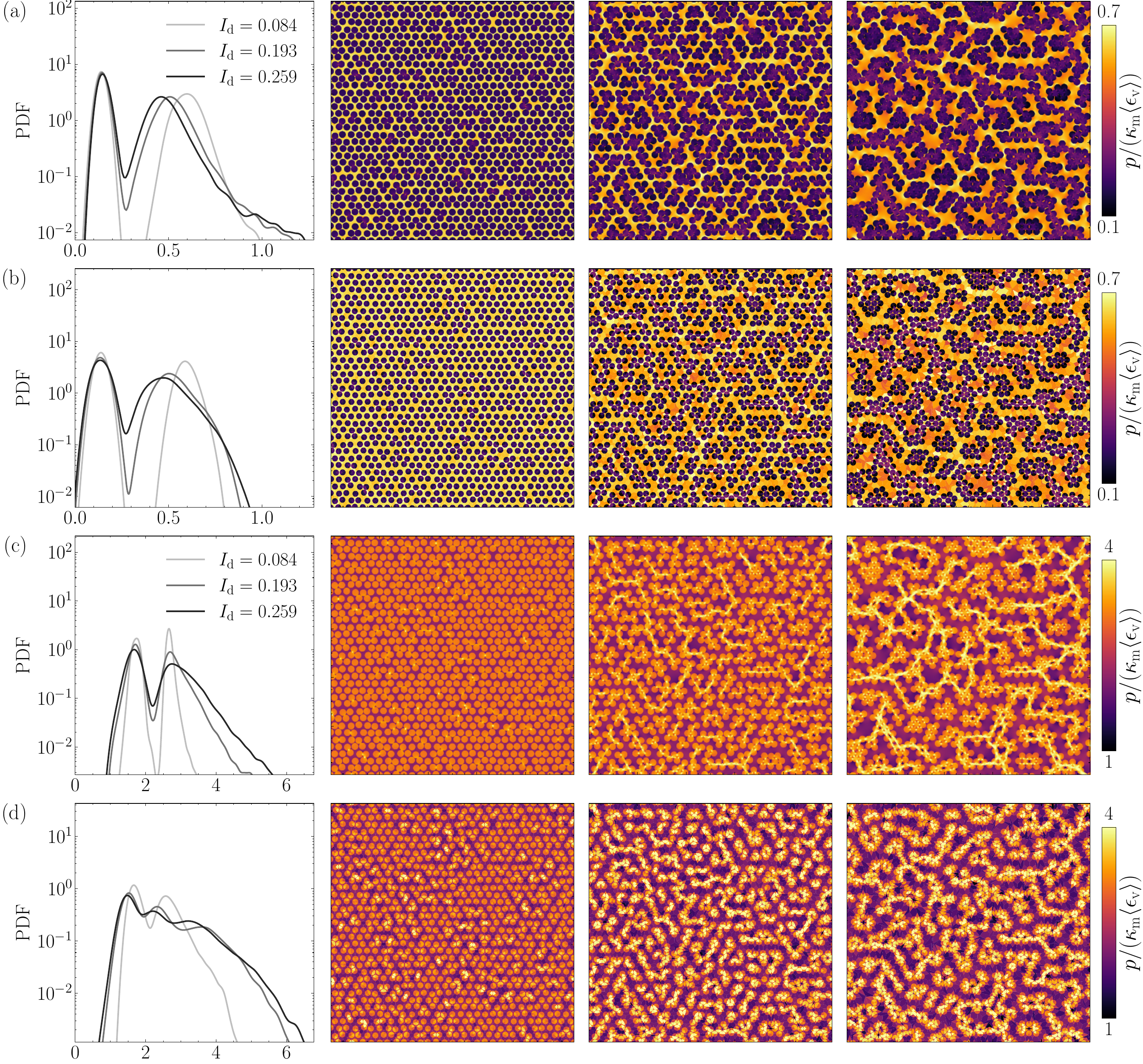}
\caption{Description follows that of Figure~\ref{fig:fem_network_stress} for the interattractively correlated microstructures with $\phi=0.5$. Local stress maps under volumetric strain for the FEM simulations (a, c) and for  the DENM (b, d); (a, b) correspond to $\gamma=0.1$; (c, d) correspond to $\gamma=10$. The left most panels show representative PDFs of the stress maps.}
\label{fig:fem_network_stress_attract}
\end{figure}

The microstructures generated with interattractive correlations (Figure~\ref{fig:fem_network_stress_attract}) sharpen these observations. For $\gamma=0.1$, aggregation confines the FEM matrix stress to the open matrix channels between the inclusion aggregates, and the network places the matrix load in the same channels. For $\gamma=10$, the FEM stress concentrates in the gaps between the aggregated inclusions, moving through the interiors of the inclusions to connect into cellular networks within the aggregates; stress chains develop when neighboring aggregates make contact. In the DENM, the highest $p$ values are observed in the inclusion sectors facing the narrowest matrix gaps, while the stress concentration in the matrix phase in the gaps between closely spaced inclusions is diffused by averaging. The largest inclusion stresses match those of the FEM model ($6.3$ against $6.2$), while the median matrix stress is $8\%$ lower than the FEM model. 

Despite these differences, the network, with three nodes per inclusion, one in the inclusion network and two in the matrix network, and no adjustable parameters, captures the essential features of the FEM stress fields: the partition of the load between the two phases, the bimodal shape of the stress distributions up to moderate disorder, their broadening with disorder, and the locations where the load is carried. It does so at a small fraction of the cost of the FEM, which makes ensembles of large microstructures accessible, as exploited in the following sections.

\subsection{Non-affinity, stress tails and effective moduli under disorder}
\label{sec:moduli_disorder}

\begin{figure}[pos=tbp]
\centering
\includegraphics[width=\linewidth]{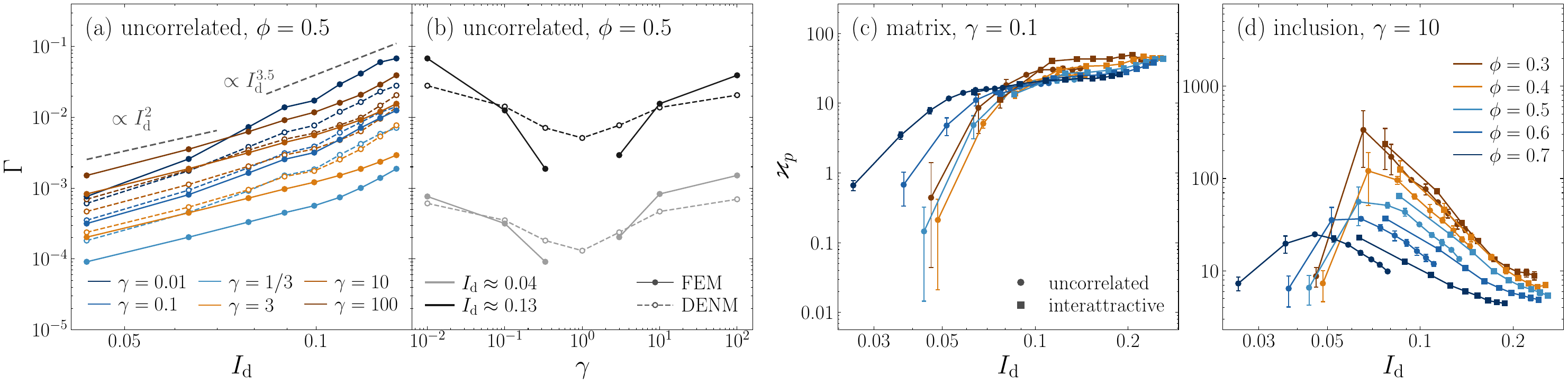}
\caption{Non-affinity and tails of the local mean stress under disorder. (a, b) The non-affinity metric $\Gamma$, Eq.~(\ref{eq:nonaffinity}), of the uncorrelated microstructures (with $\phi=0.5$) for FEM and DENM results, both at $N=1020$, plotted (a) against the disorder index $I_\mathrm{d}$, with guides $\propto I_\mathrm{d}^{2}$ and $\propto I_\mathrm{d}^{3.5}$ (dashed lines), and (b) against $\gamma$ at low ($I_\mathrm{d}\approx0.04$, gray) and high ($I_\mathrm{d}\approx0.13$, black) disorder; each curve represents the average of three replicates. (c, d) Excess kurtosis of the mean stress fields in the load-bearing phase plotted against $I_\mathrm{d}$ for (c) $\gamma=0.1$ and (d) $\gamma=10$ for the FEM results; markers and error bars represent the mean and standard deviation over three replicates and lower error bars that would reach zero are cut short on the logarithmic axis. For all panels, systems are loaded under prescribed volumetric strain and circular and square markers depict uncorrelated and interattractively correlated microstructures, respectively.}
\label{fig:stress_kurtosis}
\end{figure}

Disorder changes both the local response of the composite and its effective moduli. Locally, it induces non-affine displacements, which we measure by the non-affinity metric of \citet{didonna2005nonaffine},
\begin{equation}
\label{eq:nonaffinity}
\Gamma=\frac{\left\langle\left|\mathbf{u}_i-\langle\boldsymbol{\epsilon}\rangle\cdot\mathbf{x}_i\right|^2\right\rangle}{e^2\ell^2},
\end{equation}
where $\mathbf{u}_i$ is the displacement of inclusion $i$ --- measured by the nodal displacements in the DENM and the average displacement over the inclusion in the FEM --- $\langle\boldsymbol{\epsilon}\rangle\cdot\mathbf{x}_i$ is its affine displacement, $e$ is the amplitude of the imposed strain ($\langle\epsilon_\mathrm{v}\rangle$ or $\langle\gamma_{12}\rangle$), and $\ell$ is the spacing of the ordered lattice. Figure~\ref{fig:stress_kurtosis} shows the relationships between (a) $\Gamma$ and $I_\mathrm{d}$ for six stiffness contrasts and (b) $\Gamma$ and $\gamma$ at low and high disorder, all evaluated under prescribed volumetric strain for uncorrelated microstructures with $\phi=0.5$. It is worth noting that $\Gamma$ depends on system size, which is expected to grow logarithmically as a function of $L/\ell$~\citep{didonna2005nonaffine}. We briefly investigated these trends in the DENM systems for varying $\gamma$ at fixed disorder, $I_\mathrm{d}\approx0.12$. $\Gamma$ grew by 9\% (33\%) for $\gamma=100$ ($\gamma=0.01$) when moving from $N=240$ to $N=4200$. Thus, we compare FEM and DENM results at the same system size, $N=1020$, in Figure~\ref{fig:stress_kurtosis}(a, b).

In both models, $\Gamma$ vanishes on the ordered lattice and grows monotonically with $I_\mathrm{d}$ (Figure~\ref{fig:stress_kurtosis}(a)). Non-affinity is largest for compliant inclusions, which carry little load and are readily displaced by the surrounding matrix. At the largest degree of disorder probed for the uncorrelated microstructures, FEM gives $\Gamma=0.068$ at $\gamma=0.01$, $\Gamma=0.039$ at $\gamma=100$, and $0.002$ at $\gamma=1/3$. For small degrees of disorder, $\Gamma$ grows nearly quadratically with $I_\mathrm{d}$ --- stiff and moderately compliant inclusions, $\gamma\ge1/3$, carry local exponents of 2.2--2.5 for the FEM results --- and more steeply for strongly compliant inclusions. This is the expected linear response: Perturbed from an ordered state, the non-affine displacements are linear in the fluctuations (or variance) of the local modulus, which scales as $\sim I_\mathrm{d}^2$~\citep{didonna2005nonaffine}. For larger $I_\mathrm{d}$, the growth steepens in both models, with scaling exponents between 3.2--5.5 (compare the guides in Figure~\ref{fig:stress_kurtosis}(a)), as non-affine motion accelerates when inclusions near contact and the range of accessible $\phi_\ell$ saturates. The DENM reproduces these trends, although it demonstrates $\Gamma$ to be less sensitive to changes in $\gamma$. Additionally, in the DENM $\Gamma\ne 0$ for disordered systems when $\gamma=1$, a consequence of the localized Hill split discussed in Section~\ref{sec:moduli_disorder}.

Disorder also changes the tails of the stress distributions, which matter for the failure of composites~\citep{alava2006statistical,laubie2017stress}. We measure their weight by the excess kurtosis of the mean stress, $\varkappa_p=\langle(p-\langle p\rangle)^4\rangle/\langle(p-\langle p\rangle)^2\rangle^2-3$, which vanishes for a Gaussian distribution. Since the DENM assigns a single stress to each inclusion sector and matrix ligament, it does not resolve the tails at the scale of the FEM elements, and we thus restrict our analysis to the FEM results. Figures~\ref{fig:stress_kurtosis}(c) and (d) show $\varkappa_p$ over the elements of the load-bearing phase for $\gamma=0.1$ or $\gamma=10$. For $\gamma=0.1$, $\varkappa_p$ of the matrix stress grows monotonically with disorder, from 0.1--0.7 for the least disordered uncorrelated microstructures to 26--45 for the interattractive ones; $\varkappa_p$ for the curves pertaining to the correlated and uncorrelated microstructures align along similar asymptoting trajectories. For $\gamma=10$, the inclusion stress behaves differently. Considering the combined datasets for the correlated and uncorrelated microstructures, $\varkappa_p$ starts at small values for low $I_\mathrm{d}$, peaks at intermediate $I_\mathrm{d}$, and then falls asymptotically at large $I_\mathrm{d}$. The behavior is rationalized as follows: Near the peaks in $\varkappa_\mathrm{p}$, the inclusion stress is nearly uniform except for rare extreme values, consistent with stress concentrations at the first near-contact pairs. These near-contact pairs become common at large disorder and $\varkappa_p$ consequently drops. Figure~\ref{fig:stress_kurtosis}(d) demonstrates that the tails of the stress distributions are generally heavier for systems with lower $\phi$.

\begin{figure}[pos=tbp]
\centering
\includegraphics[width=\linewidth]{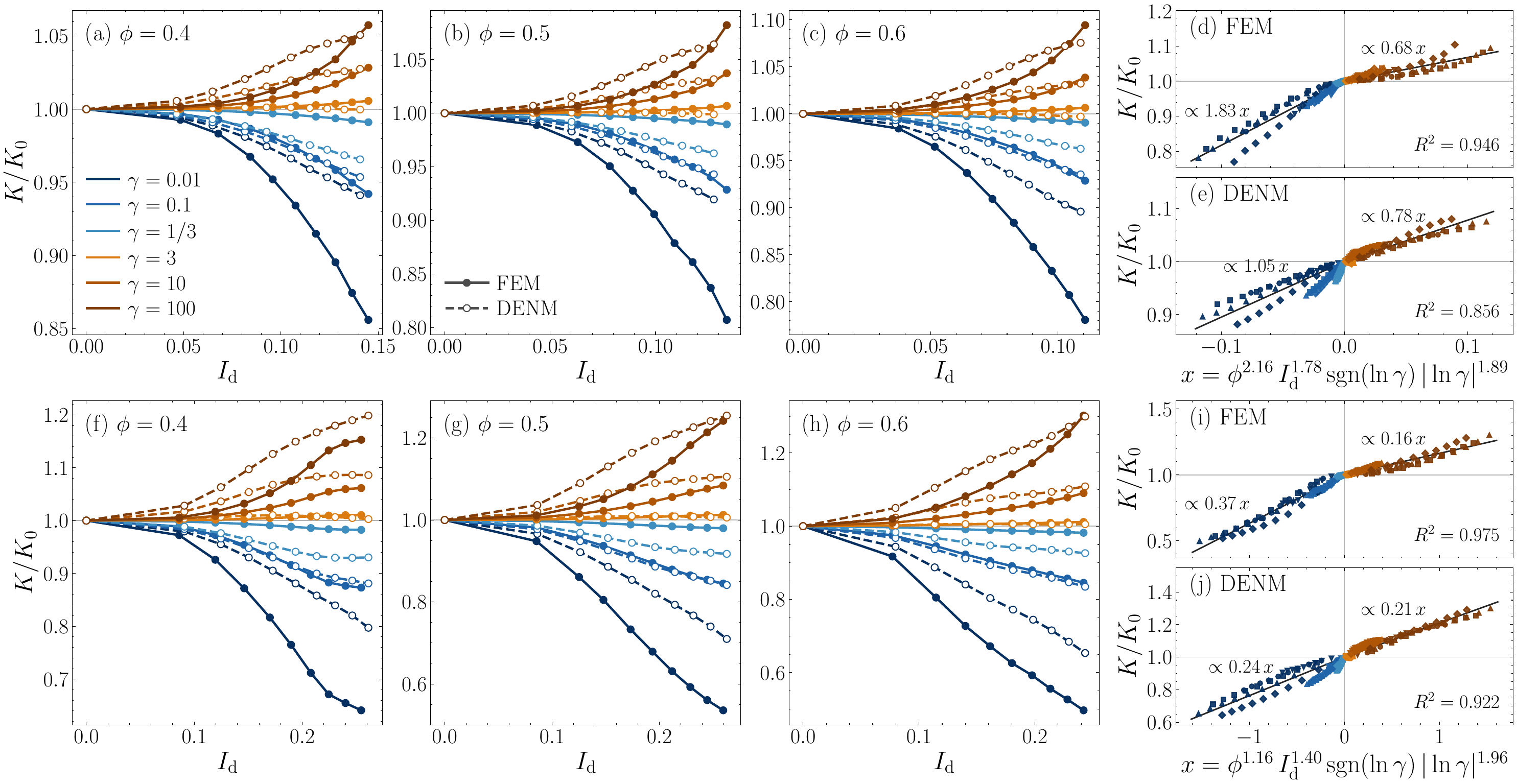}
\caption{Effective bulk modulus of the disordered composites from the FEM (solid lines, filled markers) and the DENM (dashed lines, open markers). (a--c) $K/K_0$ versus the disorder index $I_\mathrm{d}$ for the uncorrelated microstructures at $\phi=0.4$, $0.5$ and $0.6$; (f--h) the same for the interattractive microstructures. Each curve averages three replicates and is normalized by the ordered-lattice modulus $K_0$ of its own model. (d, e, i, j) Master curves of the FEM (d, i) and DENM (e, j) data for all sampled $\phi\in\{0.3,0.4,0.5,0.6,0.7\}$ against \rev{$x=\phi^a I_\mathrm{d}^b\,\mathrm{sgn}(\ln\gamma)\,|\ln\gamma|^c$, with $a$, $b$ and $c$ fitted to the combined results for $K$ and $G$ from the FEM simulations and used for both models; their values are given in the axis labels.} The marker shapes for the data along the master curves designate $\phi$: $\blacktriangledown$~0.3, $\bullet$~0.4, $\blacksquare$~0.5, $\blacktriangle$~0.6, $\blacklozenge$~0.7.}
\label{fig:fem_network_moduli_bulk}
\end{figure}

Figure~\ref{fig:fem_network_moduli_bulk} compares the FEM and DENM results for the effective bulk modulus of the disordered composites, where values of the modulus are normalized by the value of the ordered system, $K_0$. Stiffness enhancement or diminution are determined by the sign of $\gamma-1$. Disorder-induced stiffening is observed for stiff inclusions, $\gamma>1$. For instance, at $\phi=0.5$, $\gamma=100$, and the largest sampled values of disorder, $K/K_0$ is evaluated to be 1.08 (1.06) by the FEM (DENM) model for the uncorrelated microstructures, and reaches values of 1.24 (1.25) for the interattractive ones. Conversely, disorder softens a composite with compliant inclusions, $\gamma<1$, where the DENM underpredicts the softening demonstrated by FEM. At $\phi=0.5$ and $\gamma=0.01$, $K/K_0$ drops to 0.92 against 0.81 for the uncorrelated microstructures, and to 0.71 against 0.54 for the interattractive ones.

In both models, the data for all area fractions and contrasts collapse approximately onto empirical master curves when plotted against \rev{$x=\phi^a I_\mathrm{d}^b\,\mathrm{sgn}(\ln\gamma)\,|\ln\gamma|^c$} in Figures~\ref{fig:fem_network_moduli_bulk}(d, e, i, j). The exponents \rev{$a$, $b$ and $c$} are fitted to the FEM for each family of microstructures, jointly over the volumetric expansion and simple shear experiments; for reference, Figure~S1 of the Supplementary Material (Section~S2) provides equivalent plots to Figure~\ref{fig:fem_network_moduli_bulk} for the disorder-induced stiffening and softening of the bulk effective shear modulus. \rev{The DENM data are plotted with the same three FEM-calibrated exponents, so that the two models are compared on a common axis. The contrast term vanishes at $\gamma=1$, where the composite is singly phased. The fitted exponent, $c=1.9$ and $2.0$ for the uncorrelated and interattractive microstructures, is an effective exponent over the sampled contrasts and we note that close to unit contrast a cubic onset is expected~\citep[Eqs.~(20.174)--(20.182) and Section~21.2.2]{torquato2002random}. The differences in the moduli between inclusion and matrix phases are measured by $\gamma-1$, so that the disorder-induced changes to $K-K_0$ and $G-G_0$, which compare microstructures of equal area fraction, vary as $(\gamma-1)^3\approx(\ln\gamma)^3$ as $\gamma\to1$ and change sign at $\gamma=1$~\citep{silnutzer1972effective,milton1982bounds}. Consistent with the theoretical scaling, the exponent of the FEM response, estimated jointly for stiff and compliant inclusions, is $2.6$--$2.9$ over the moderate contrasts $0.1\leq\gamma\leq10$, but $1.5$--$2.1$ over the extreme contrasts between $\gamma=0.01$ and $0.1$ and between $\gamma=10$ and $100$.} For the uncorrelated microstructures, the exponent for $I_\mathrm{d}$ is close to two, $b=1.8$, as expected at small disorder. Starting from an ordered lattice, \cite{didonna2005nonaffine} showed that fluctuations in the local modulus of an elastic network scale linearly with the mean squared displacement amplitude. Since $I_\mathrm{d}$ grows linearly with the displacement amplitude, the quadratic scaling in $I_\mathrm{d}$ is well rationalized. For the interattractive microstructures, which reach larger disorder though experience diminished Monte Carlo displacement amplitudes as inclusions aggregate, the fit gives a smaller exponent, $b=1.4$. The reduced exponent suggests that the early disorder generation in the correlated microstructures sets the preferred stress pathways, and that subsequent aggregation is less sensitive to modifying the profiles, acting rather to reinforce them. 

The modulus varies linearly with $x$ on either side of $x=0$, with different slopes for softening ($x<0$) and stiffening ($x>0$), and here the models differ in two respects. First, the FEM softens \rev{two to three} times more steeply than it stiffens --- i.e., disorder costs a composite with compliant inclusions far more stiffness than it gains with stiff inclusions --- whereas \rev{the DENM softens and stiffens at nearly the same rate: on the common axis it softens 1.5--2 times less steeply than the FEM and stiffens about as steeply.} Second, for the FEM results the sign of the response corresponds to the sign of $\ln\gamma$. In every disordered microstructure, disorder softens the composite for $\gamma<1$ and stiffens it for $\gamma>1$ as expected, since the response should vanish if the composite is singly phased, $\gamma=1$. \rev{The master variable carries this sign by construction. In the DENM, the sign change lies instead near $\gamma\approx3$, reflecting a disorder-induced softening that originates in the Hill split of the stiffnesses between the two networks (see below), so that its data for $\gamma=3$ fall close to or below unity at small positive $x$ in Figures~\ref{fig:fem_network_moduli_bulk}(e, j).} The shear modulus shows the same trends (Supplementary Material, Section~S2): for compliant inclusions, the DENM again softens much less than the FEM ($G/G_0=0.94$ against $0.73$ for the uncorrelated and $0.69$ against $0.52$ for the interattractive microstructures at $\phi=0.5$ and $\gamma=0.01$), and its shear moduli collapse less well onto the master curve.

The non-affinity accounts for these differences between the two models (Figure~\ref{fig:stress_kurtosis}(b)). At extreme contrast, the DENM deforms more affinely and experiences less microstructural relaxation than the FEM; for compliant inclusions, where the FEM modulus lies close to the Reuss-averaged local stiffness, DENM is unable to replicate the observed softening. Near unit contrast for $\gamma=1/3$ or $3$, the DENM instead deforms less affinely than the FEM. The limiting case $\gamma=1$ isolates this effect. The two phases are then identical and the exact moduli should be independent of disorder, yet at the largest disorder the DENM softens to $K/K_0=0.98$ (uncorrelated) and $0.96$--$0.97$ (interattractive). This residual relaxation originates in the Hill split, which for identical phases reduces to $\phi_{ij}\kappa$ and $(1-\phi_{ij})\kappa$ for the inclusion and matrix networks, respectively. Under the construction of our model, an affine deformation map leaves each network out of balance at its nodes, and the two networks do not balance themself independently. The resulting relaxation shifts the sign change of the disorder induced softening/stiffening, $K-K_0$, of the DENM from $\gamma=1$ to $\gamma\approx3$.

\subsection{Percolation of the local stress}
\label{sec:percolation}

\begin{figure}[pos=tbp]
\centering
\includegraphics[width=\linewidth]{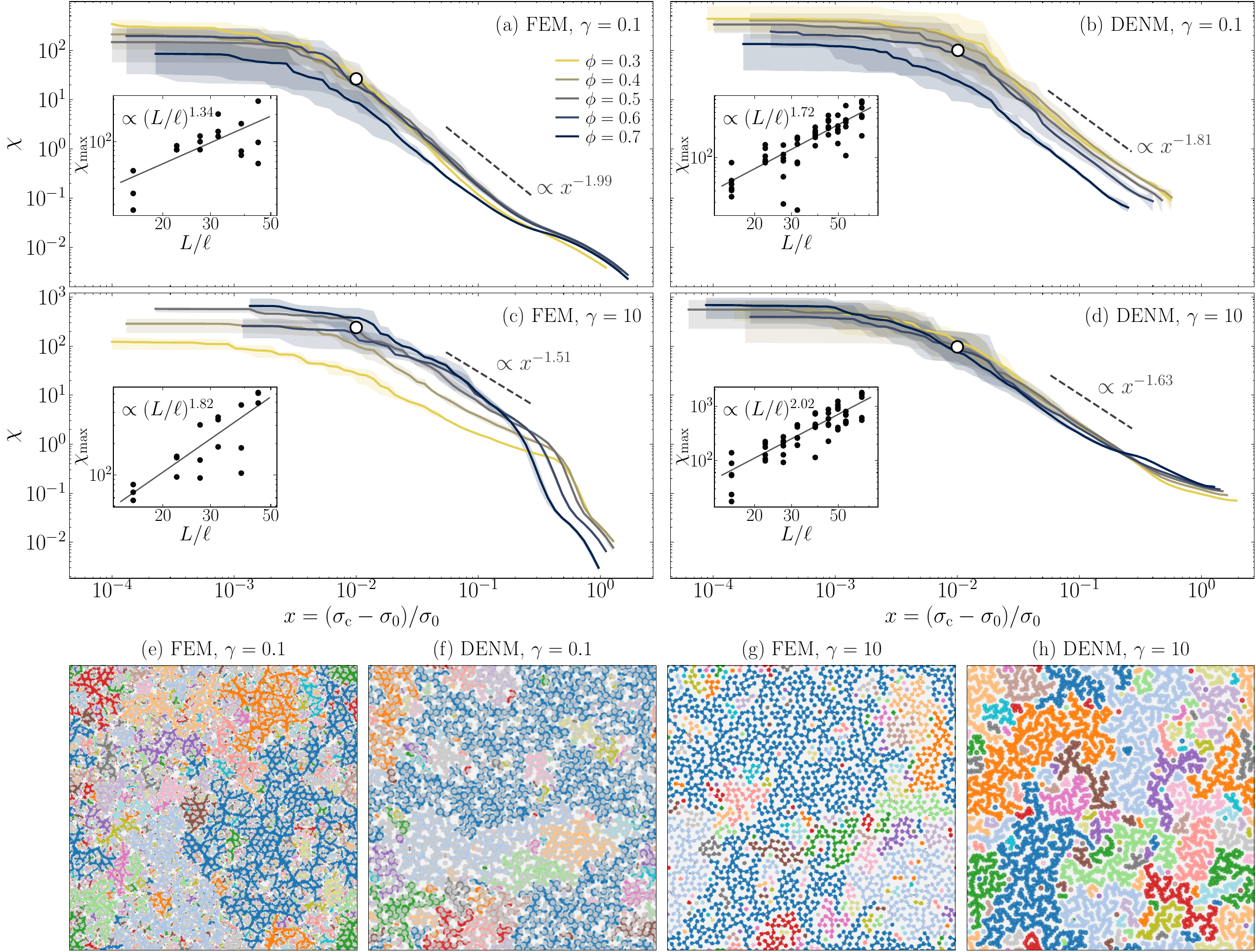}
\caption{Percolation of the local mean stress for the most disordered uncorrelated microstructures, from the FEM (a, c) and the DENM (b, d). (a--d) Susceptibility $\chi$ against the reduced distance from the threshold, $x=(\sigma_\mathrm{c}-\sigma_0)/\sigma_0$, for $\gamma=0.1$ (a, b) and $\gamma=10$ (c, d) and area fractions $\phi=0.3$ to $0.7$ at $N=2016$ (mean and range over three replicates for the FEM and six realizations for the DENM); the dashed lines are power-law fits for $\phi=0.5$ over $0.05\le x\le0.3$; open circles mark the thresholds of the maps on the $\phi=0.5$ curves; the insets show the plateau height $\chi_\mathrm{max}$ for $\phi=0.5$ against the linear system size $L/\ell=\sqrt{N}$, one point per realization, for $N=240$ to $2016$ (FEM) and $4200$ (DENM). (e--h) Clusters at $x=0.01$ for $\phi=0.5$ and $N=2016$ (a single realization, the same microstructure in both models): FEM (e) and DENM (f) for $\gamma=0.1$, FEM (g) and DENM (h) for $\gamma=10$; each cluster has its own color, inactive inclusions are dark gray and inactive matrix light gray.}
\label{fig:percolation_random}
\end{figure}

\begin{figure}[pos=tbp]
\centering
\includegraphics[width=\linewidth]{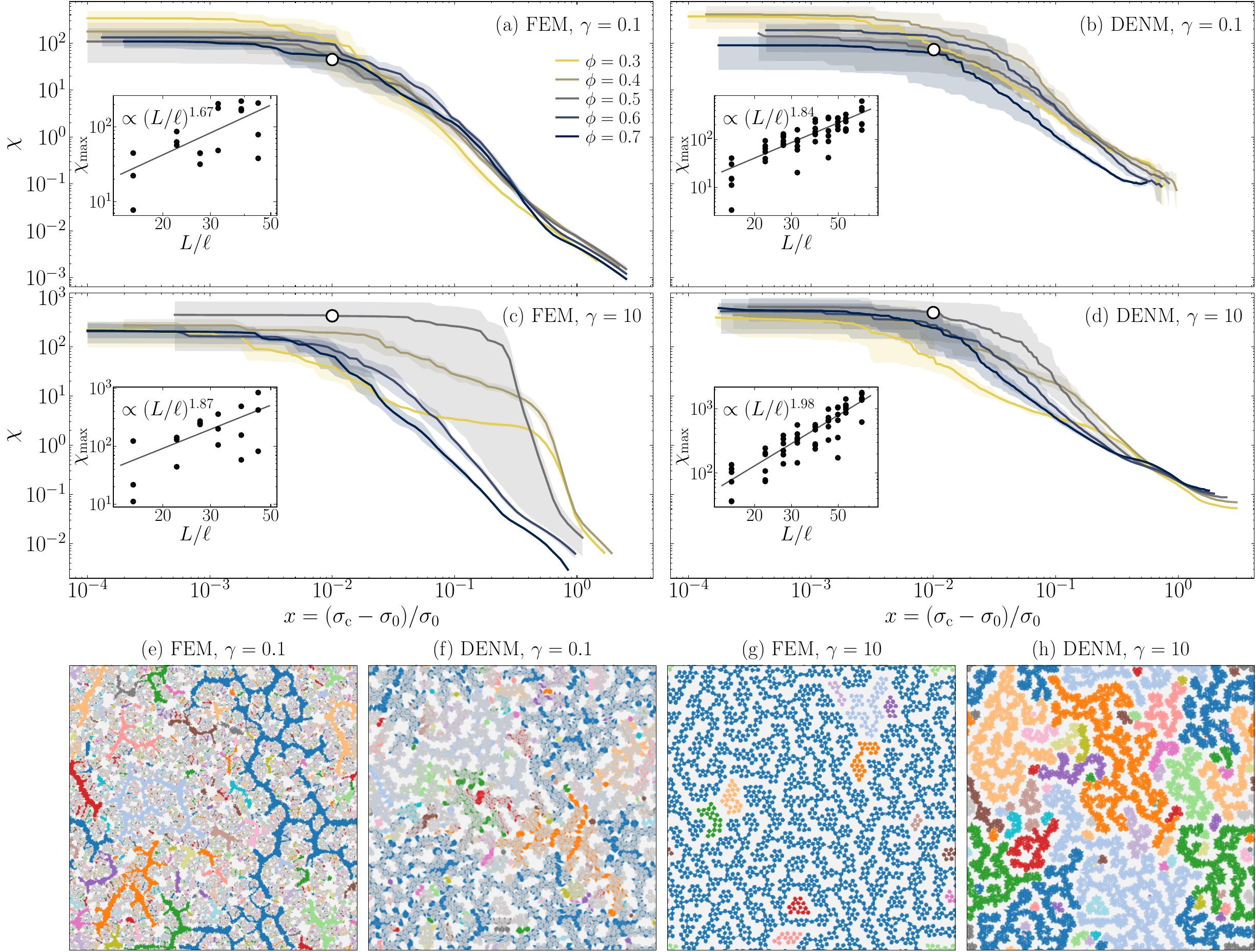}
\caption{As Figure~\ref{fig:percolation_random}, for the most disordered interattractive microstructures, without power-law fits.}
\label{fig:percolation_attract}
\end{figure}

To characterize how the high-stress regions connect across the microstructure, we perform a percolation analysis. We threshold the mean-stress fields at a critical stress $p\ge\sigma_\mathrm{c}$ and identify the connected regions of the domain --- the clusters --- under the resulting binary map. As the DENM is discretized into inclusion sectors and matrix ligaments, as per Section~\ref{sec:localization}, we define sectors and ligaments to be connected if they share an edge. Similarly for the FEM, elements are connected across shared edges, so that the clusters are the connected sets of the continuous stress field in which the mean stress exceeds $\sigma_\mathrm{c}$. As we sweep $\sigma_\mathrm{c}$ from the largest local mean stress downward the clusters grow and merge until one of them percolates at $\sigma_0$, which we call the percolation threshold of the stress. Because both phases carry nonzero stress at finite contrast, a spanning cluster always appears once $\sigma_\mathrm{c}$ is low enough; $\sigma_0$ is thus the spanning threshold of the excursion set $\{p\ge\sigma_\mathrm{c}\}$ of the stress field, a morphological statistic of that field rather than a mechanical phase transition or a rigidity-percolation threshold, and it is distinct from the geometric connectivity of the inclusions to be examined in Section~\ref{sec:correlation}. We use the standard criterion for periodic systems~\citep{newman2000efficient,newman2001fast}: A cluster percolates, and is then called the spanning cluster, when it connects to its own periodic image in either direction. We note that a cluster can reach opposite edges of a map without yet percolating, as in Figure~\ref{fig:percolation_attract}(e, g). The thresholding itself is analogous to the analysis of force networks in granular packings~\citep{pathak2017force}, with the local stress in place of the interparticle force. Below the threshold we record the susceptibility
\begin{equation}
\chi= \frac{\sum_s s^2 n_s}{\sum_s s\,n_s},
\end{equation}
which measures the mean size of a cluster identified by randomly sampling an active coordinate within the domain. Above, $n_s$ is the number of clusters of size $s$ and $s$ is normalized by the area of an inclusion. In Figures~\ref{fig:percolation_random} and \ref{fig:percolation_attract}, we plot $\chi$ against the reduced distance from the threshold, $x=(\sigma_\mathrm{c}-\sigma_0)/\sigma_0$, with each realization measured from its own $\sigma_0$. The curves are generated for several inclusion area fractions, from $\phi=0.3$ to $0.7$, and insets portray the finite-size scaling of the peak, $\chi_\mathrm{max}$ --- as measured for varying microstructural realizations at varying size $N$ and at $\phi=0.5$ --- at percolation.

Starting with the uncorrelated microstructures, Figure~\ref{fig:percolation_random} shows $\chi$ against the distance from the threshold in both models. The two models share the main features of the sweep. Close to the threshold, $\chi$ saturates at a plateau whose height is limited by the size of the domain and grows as the system size increases, as $\chi_\mathrm{max}\propto(L/\ell)^{1.34}$ (FEM) and $(L/\ell)^{1.72}$ (DENM) for $\gamma=0.1$ and as $(L/\ell)^{1.82}$ and $(L/\ell)^{2.02}$ for $\gamma=10$ (Figure~\ref{fig:percolation_random}(a)--(d), insets); thus, both models show the same trend with contrast, a smaller size exponent for compliant than for stiff inclusions, though the magnitudes differ. These exponents rest on a few realizations with strong scatter between them and on a limited range of sizes, so we do not assign the clusters to a universality class; they nevertheless suggest that compliant (stiff) inclusions produce clusters of lower (higher) apparent fractal dimension than random percolation in two dimensions, for which $\chi_\mathrm{max}\propto L^{1.79}$~\citep{sahimi1994applications}; for compliant inclusions, the clusters meander around and between inclusions, generating a tenuous network with lots of interface between the active and inactive regions, while stiff inclusions activate both the inclusion and matrix phase, producing more space filling cluster growth --- particularly in the DENM. Farther from the threshold, $\chi$ decays as a power law, $\chi\propto x^{-\gamma_\mathrm{p}}$, with exponents of similar magnitude in the two models. Fitted over $0.05\le x\le0.3$ for $\phi=0.5$, $\gamma_\mathrm{p}=1.99$ (FEM) and $1.81$ (DENM) for $\gamma=0.1$, and $1.51$ and $1.63$ for $\gamma=10$, indicating the difference in character of percolating stress through the matrix phase directly ($\gamma=0.1$) or percolating the system by bridging adjacent, stiff inclusions by chains connecting through the matrix phase ($\gamma=10$). This behavior is visualized by the load paths in the cluster maps (Figure~\ref{fig:percolation_random}(e)--(h)). In both cases, the clusters grow and merge gradually as $\sigma_\mathrm{c}$ is lowered, without a single load path forming abruptly, so that the stress percolates much like a random field with short-range correlations.

The models differ in how stiff inclusions enter the sweep. In the FEM, the interior of a stiff inclusion is loaded nearly uniformly, so that each inclusion becomes active as a whole within a narrow range of $\sigma_\mathrm{c}$. Far from the threshold, $\chi$ therefore rises steeply, increasingly so with $\phi$, until nearly all inclusions are active; once the inclusions are active, the fitted exponent grows from $\gamma_\mathrm{p}=0.94$ at $\phi=0.3$ to $2.52$ at $\phi=0.7$. Closer to the threshold, the loaded matrix gaps bridge the inclusions into extended clusters. The DENM assigns a separate stress to each sector of an inclusion, so that an inclusion becomes active sector by sector, beginning with the sectors that face the narrowest gaps; the steep regime is smoothed out, the curves for different $\phi$ nearly collapse, and $\gamma_\mathrm{p}$ varies less and in the opposite direction, from 1.69 to 1.19. For compliant inclusions, where the matrix carries the load in both models, the DENM follows the FEM more closely. $\gamma_\mathrm{p}$ varies little with $\phi$ (1.5--2.0 in the FEM and 1.8--2.0 in the DENM), and the plateau falls with $\phi$ in both. The bridging regime, which governs the approach to percolation, is common to both models at both contrasts. The DENM thus captures how the stress percolates, through the matrix ligaments for compliant inclusions and through the near-contact gaps between stiff inclusions, but not the activation of uniformly loaded stiff inclusions far from the threshold.

Figure~\ref{fig:percolation_attract} repeats Figure~\ref{fig:percolation_random} for the most disordered interattractively correlated microstructures. Aggregation changes how the clusters grow as $\sigma_\mathrm{c}$ approaches $\sigma_0$, and the change depends on the stiffness contrast. Away from the threshold, the susceptibility no longer universally decays as a clean power law, so no fits are drawn. For compliant inclusions, $\chi$ falls off more steeply with the distance from the threshold than in the uncorrelated microstructures and more markedly so for the FEM than the DENM. The loaded matrix ligaments thus join into extended clusters in a narrower stress threshold window. For stiff inclusions, the FEM shows two regimes. At low and intermediate area fractions, the $\chi$ plateaus extend farther from the normalized threshold; near the threshold a single cluster already covers most of the domain (Figure~\ref{fig:percolation_attract}(g)). The stiff inclusion aggregates, bridged by the near-contact matrix gaps, form large clusters early in the sweep, so that the approach to percolation is governed by the merger of a few aggregate-scale clusters rather than by gradual connectivity of individual inclusions. This makes the cluster growth even more space filling than for the uncorrelated microstructures. At high area fractions, the aggregates merge into a nearly continuous inclusion phase, and $\chi$ again decays steeply, as for the uncorrelated microstructures. The DENM does not reproduce this division --- or at least not as pronouncedly. Its decay changes with $\phi$ without a clearly distinguished behavior between low- from high-$\phi$ simulations, so the DENM captures the effect of aggregation on the matrix-carried load paths of compliant inclusions, but not the early, aggregate-scale percolation of stiff inclusions. The difference in behavior is due to the stress averaging over matrix ligaments, which consequently do not reproduce the stress concentration along narrow bridges; relative to the FEM simulations, each activated bridging ligament in the DENM substantially increases $s$.

\begin{figure}[pos=tbp]
\centering
\includegraphics[width=\linewidth]{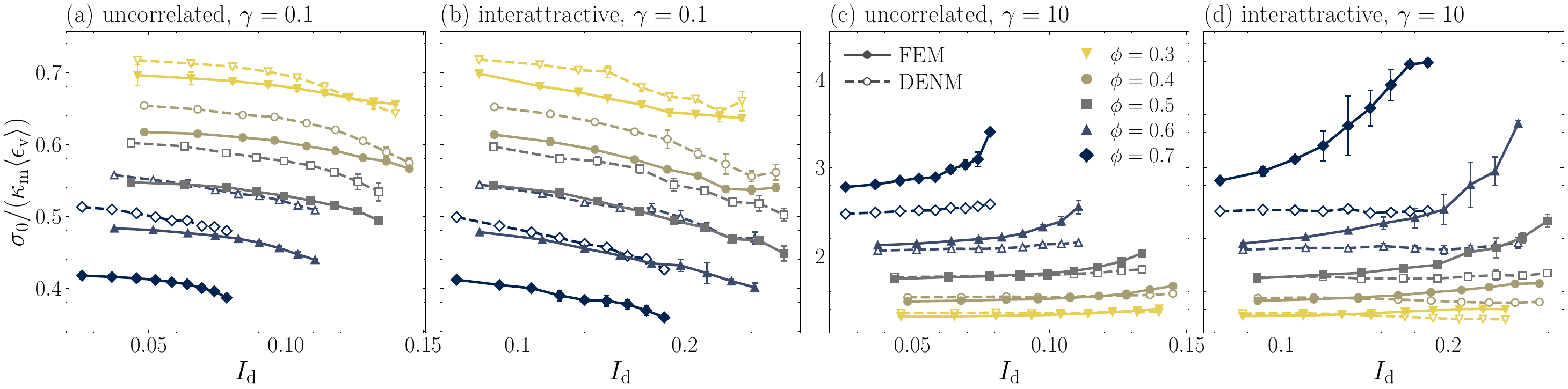}
\caption{Percolation threshold $\sigma_0$ of the local mean stress, normalized by $\kappa_\mathrm{m}\langle\epsilon_\mathrm{v}\rangle$, against the disorder index $I_\mathrm{d}$ for the FEM (solid lines, filled markers) and the DENM (dashed lines, open markers) over the \rev{disordered realizations} of each sequence (mean and standard deviation over three replicates): (a, b) $\gamma=0.1$ and (c, d) $\gamma=10$, for the uncorrelated (a, c) and interattractive (b, d) microstructures. The marker shape gives $\phi$ and all simulations were run for $N=1020$.}
\label{fig:sigma0_disorder}
\end{figure}

The percolation threshold also depends on the disorder (Figure~\ref{fig:sigma0_disorder}). In the FEM, $\sigma_0$ follows the moduli: It shifts monotonically with $I_\mathrm{d}$, downward for compliant and upward for stiff inclusions. For compliant inclusions, the threshold falls gradually and almost linearly with the disorder at every area fraction, and the DENM follows this decline closely in both families. For stiff inclusions, the FEM threshold stays nearly constant at small disorder and then rises sharply at the largest disorder. This upturn is strongest at high $\phi$ and in the interattractive microstructures, where the $\sigma_0$ values of the replicates also scatter most, and it far exceeds the stiffening of the composite over the same \rev{range of disorder}. Thus, the local stress field reorganizes much more than the effective stiffness suggests. The threshold of the DENM, in contrast, remains nearly flat. The upturn thus stems from features of the stress field below the resolution of the DENM, in highly loaded matrix gaps that bridge stiff inclusions and stiff inclusion aggregates as they approach contact.

A direct comparison of the clusters of the two models is limited by their resolution. To compare them at the same resolution, we average the FEM mean stress by area over the inclusion sector and the matrix ligament of each site and compare the resulting coarse-grained field with the DENM site-by-site (Table~\ref{tab:percolation_matched}). We use two statistics. (i) The Spearman rank correlation, $\rho_\mathrm{i}$ over the inclusion sectors and $\rho_\mathrm{m}$ over the matrix ligaments measures whether the two models order the sites of a phase by their stress in the same way, irrespective of the stress magnitudes. Here, $\rho=1$ for identical ordering, $\rho=0$ for uncorrelated orderings, and $\rho<0$ for anti-correlated ranking. Separately, we evaluate the overlap between the active regions of the FEM and DENM output. At its percolation threshold, the coarse-grained FEM field is active over an area fraction $f_0$. In each model, we mark as active the most highly stressed sites that together cover this area fraction, which gives the sets $\mathcal{S}_\mathrm{FEM}$ and $\mathcal{S}_\mathrm{DENM}$, and measure their agreement by (ii) the Jaccard index $J=|\mathcal{S}_\mathrm{FEM}\cap\mathcal{S}_\mathrm{DENM}|/|\mathcal{S}_\mathrm{FEM}\cup\mathcal{S}_\mathrm{DENM}|$: the area active in both models divided by the area active in either. $J=1$ for identical active regions. Even two unrelated sets with the same area fraction partly overlap, on average by $J_\mathrm{rand}=f_0/(2-f_0)$, so $J$ is meaningful only relative to this chance value, which grows with $f_0$. 

For the uncorrelated microstructures, the two models agree on which sites of the load-carrying phase are most highly stressed (see Table~\ref{tab:percolation_matched}). The agreement is weaker in the secondary phase, that is, in the compliant inclusions and --- increasingly with $\phi$ --- in the matrix between stiff inclusions. Aggregation in the interattractive microstructures leaves the ranking of the inclusion sectors intact but degrades that of the matrix at both contrasts. For stiff inclusions, the matrix stresses of the two models become essentially uncorrelated, and at the lowest area fraction even anticorrelated. This is the regime in which the DENM misses the aggregate-scale percolation of Figure~\ref{fig:percolation_attract}, where stress concentrates along the narrow bridges between aggregated inclusions. Because most of the area is already active at the threshold for stiff inclusions, $J$ is close to $J_\mathrm{rand}$ there, and the rank correlation is the more informative measure.

\begin{table}[pos=b]
\centering
\caption{Agreement between the DENM and the FEM stress field coarse-grained onto the sites of the DENM, for the most disordered microstructures at $N=2016$ (mean over three replicates): the Spearman rank correlation of the site stress over the inclusion sectors ($\rho_\mathrm{i}$) and over the matrix ligaments ($\rho_\mathrm{m}$), and the area-weighted Jaccard index $J$ of the active sites of the two models when the same area fraction is active, namely that at the percolation threshold of the coarse-grained FEM, with the value $J_\mathrm{rand}$ expected by chance for independent sets of area fraction $f_0$ in parentheses. The last two columns of each family concern the mean stress averaged over the Voronoi cells: the error of the area-weighted mean of the DENM, $\Delta\langle p\rangle=\langle p\rangle_\mathrm{DENM}/\langle p\rangle_\mathrm{FEM}-1$, and the excess kurtosis $\varkappa_p$ of the cell stresses, FEM/DENM.}
\label{tab:percolation_matched}
\footnotesize
\setlength{\tabcolsep}{3.5pt}
\begin{tabular}{llccccccccccc}
\toprule
 & & \multicolumn{5}{c}{uncorrelated} & & \multicolumn{5}{c}{interattractive} \\
\cmidrule{3-7} \cmidrule{9-13}
$\phi$ & $\gamma$ & $\rho_\mathrm{i}$ & $\rho_\mathrm{m}$ & $J$ ($J_\mathrm{rand}$) & $\Delta\langle p\rangle$ (\%) & $\varkappa_p$ & & $\rho_\mathrm{i}$ & $\rho_\mathrm{m}$ & $J$ ($J_\mathrm{rand}$) & $\Delta\langle p\rangle$ (\%) & $\varkappa_p$ \\
\midrule
$0.3$ & $0.1$ & $0.42$ & $0.85$ & $0.85$ ($0.32$) & $+0.0$ & $0.62{/}{0.41}$ & & $0.46$ & $0.49$ & $0.69$ ($0.28$) & $+2.2$ & $2.90{/}{1.77}$ \\
 & $1/3$ & $0.45$ & $0.83$ & $0.85$ ($0.34$) & $-2.3$ & $0.52{/}{0.26}$ & & $0.45$ & $0.35$ & $0.65$ ($0.29$) & $-3.0$ & $4.72{/}{1.33}$ \\
 & $3$ & $0.54$ & $0.57$ & $0.72$ ($0.41$) & $-0.4$ & $0.85{/}{0.85}$ & & $0.68$ & $-0.27$ & $0.67$ ($0.57$) & $-0.6$ & $8.15{/}{6.66}$ \\
 & $10$ & $0.58$ & $0.51$ & $0.70$ ($0.41$) & $+0.3$ & $1.31{/}{1.23}$ & & $0.71$ & $-0.38$ & $0.63$ ($0.56$) & $+2.6$ & $10.31{/}{9.82}$ \\
$0.5$ & $0.1$ & $0.52$ & $0.86$ & $0.86$ ($0.19$) & $-0.1$ & $0.08{/}{0.18}$ & & $0.69$ & $0.59$ & $0.66$ ($0.17$) & $-0.5$ & $-0.21{/}{-0.02}$ \\
 & $1/3$ & $0.59$ & $0.81$ & $0.82$ ($0.19$) & $-3.2$ & $-0.05{/}{0.07}$ & & $0.68$ & $0.39$ & $0.62$ ($0.18$) & $-6.4$ & $0.00{/}{0.10}$ \\
 & $3$ & $0.70$ & $0.57$ & $0.82$ ($0.53$) & $-0.7$ & $0.15{/}{0.54}$ & & $0.69$ & $0.09$ & $0.72$ ($0.59$) & $-0.7$ & $0.33{/}{1.21}$ \\
 & $10$ & $0.73$ & $0.51$ & $0.81$ ($0.54$) & $-0.2$ & $0.58{/}{0.73}$ & & $0.72$ & $0.06$ & $0.69$ ($0.58$) & $+1.4$ & $1.20{/}{1.84}$ \\
$0.7$ & $0.1$ & $0.72$ & $0.81$ & $0.79$ ($0.08$) & $-1.1$ & $-0.18{/}{-0.11}$ & & $0.79$ & $0.41$ & $0.60$ ($0.09$) & $-2.3$ & $-0.85{/}{-0.39}$ \\
 & $1/3$ & $0.77$ & $0.61$ & $0.71$ ($0.09$) & $-2.5$ & $-0.24{/}{-0.15}$ & & $0.73$ & $0.15$ & $0.56$ ($0.10$) & $-4.4$ & $-1.05{/}{-0.36}$ \\
 & $3$ & $0.82$ & $0.31$ & $0.88$ ($0.68$) & $-0.8$ & $-0.21{/}{0.06}$ & & $0.65$ & $0.01$ & $0.82$ ($0.73$) & $-0.6$ & $-1.20{/}{0.28}$ \\
 & $10$ & $0.85$ & $0.31$ & $0.88$ ($0.69$) & $-0.4$ & $-0.06{/}{0.02}$ & & $0.71$ & $0.09$ & $0.81$ ($0.72$) & $+0.9$ & $-0.67{/}{-0.48}$ \\
\bottomrule
\end{tabular}

\end{table}

\subsection{Spatial correlation and connectivity of the aggregates}
\label{sec:correlation}

In Section~\ref{sec:moduli_disorder}, the disorder-induced changes to the moduli of each family of microstructures are well represented by power-law relations in terms of $\phi$ and $I_\mathrm{d}$, and the stronger response of the interattractive microstructures follows mainly from the larger disorder that aggregation produces (Section~\ref{sec:microstructures}). The disorder index is, however, a single fixed-window variance, which retains the two-point correlations only within about one lattice spacing. It is blind to at least two features of aggregation that could act on the response separately: the spatial arrangement of the dense and dilute regions over larger distances, and the connectivity of the inclusions across the domain. We test each in turn. For equal $\phi$ and $I_\mathrm{d}$, the interattractive microstructures are more strongly correlated in space as evidenced by the radial distribution functions and the two-point correlation function plotted in Figures~\ref{fig:disorder_displacement} and \ref{fig:disorder_attraction}. Relative to the uncorrelated microstructures, spatial correlation reduces the effect of disorder on the FEM resolved moduli, non-affinity, and percolation threshold, and we observe a marginal increase in the tails of the stress distributions in stiff inclusions (Figure~\ref{fig:stress_kurtosis}(d)). The correlation also changes how the response scales with composition and disorder. The master curves of the two families in Figure~\ref{fig:fem_network_moduli_bulk} take the same form, with nearly the same $c$, but the exponents of the interattractive microstructures are smaller, $a$ reduces from 2.2 for the uncorrelated structures to $1.2$ in the correlated structures for $\phi$ and $b$ reduces from $1.8$ to $1.4$ for $I_\mathrm{d}$.

\begin{figure}[pos=tbp]
\centering
\includegraphics[width=\linewidth]{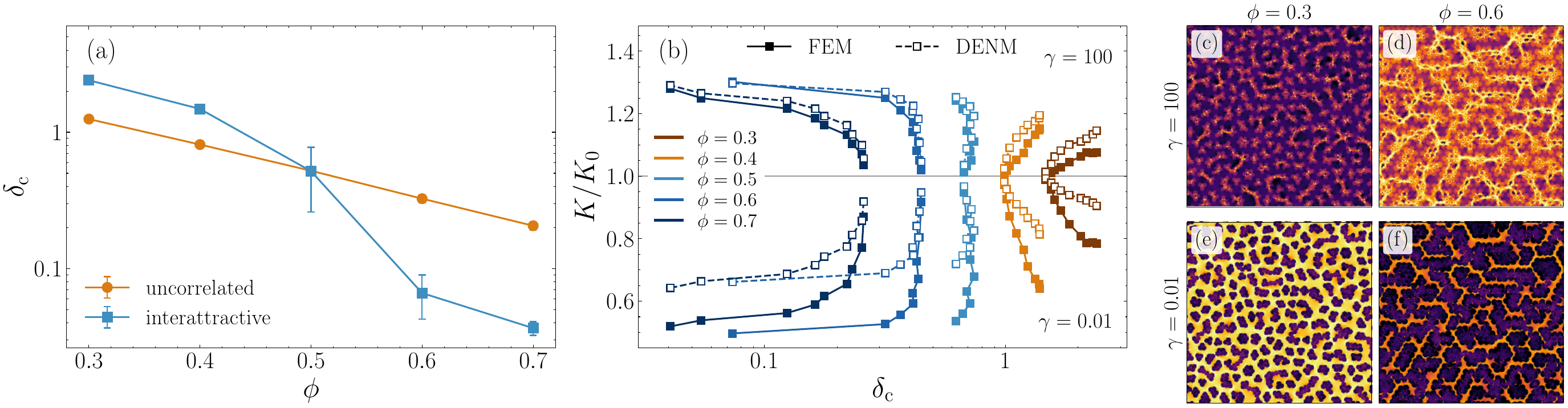}
\caption{Percolation of the inclusion aggregates and the bulk modulus. (a) Critical gap $\delta_\mathrm{c}$ against $\phi$ at the largest disorder (mean and standard deviation over three replicates); uncorrelated (correlated) microstructures are indicated by orange circles (blue squares). (b) $K/K_0$ against $\delta_\mathrm{c}$ along the interattractive sequences at $\gamma=100$ (above 1; disorder-induced stiffening) and $\gamma=0.01$ (below 1; disorder-induced softening) from the FEM (solid lines, filled markers) and the DENM (dashed lines, open markers) simulations; disorder increases away from $K/K_0=1$. (c--f) FEM maps of the local mean stress $|p|/(\kappa_\mathrm{m}\langle\epsilon_\mathrm{v}\rangle)$ in the most disordered interattractive microstructures with $\phi=0.3$ (c, e) and $\phi=0.6$ (d, f), for stiff ($\gamma=100$; c, d) and compliant ($\gamma=0.01$; e, f) inclusions; each row shares one logarithmic color scale, from 1 to 9 in (c, d) and from 0.008 to 0.8 in (e, f), with dark colors for low and light colors for high stress.}
\label{fig:aggregate_percolation}
\end{figure}

To test the role of connectivity, we link two Delaunay neighbors when their surface gap $h$ is smaller than $\delta R$ and define the critical gap $\delta_\mathrm{c}$ as the smallest $\delta$ at which an aggregate of linked inclusions percolates, with the criterion of Section~\ref{sec:percolation}. It is the widest gap that the best-connected path of inclusions has to cross. In the uncorrelated microstructures, $\delta_\mathrm{c}$ decreases smoothly with $\phi$ (Figure~\ref{fig:aggregate_percolation}(a)). Aggregation sharpens this into a geometric transition (squares in Figure~\ref{fig:aggregate_percolation}(a)). At low area fractions, the aggregates are separated by wide matrix regions, whereas at high area fractions they percolate across gaps of a few percent of the radius, with a broad, realization-dependent crossover near $\phi=0.5$.

Figure~\ref{fig:aggregate_percolation}(b) demonstrates that this geometric transition has no mechanical counterpart. Along the interattractive sequences, the bulk modulus changes steadily with the disorder. However, whether the aggregates remain unconnected ($\phi=0.3$), keep a nearly constant critical gap ($\phi=0.5$), or connect across ever narrower gaps ($\phi=0.6$) as $I_\mathrm{d}$ grows, the modulus shows no critical behavior. The percolation threshold of the stress likewise follows the disorder rather than any sensitivity to the connectivity threshold. Both models agree on this, the DENM following the FEM closely for stiff inclusions and, as in Section~\ref{sec:moduli_disorder}, softening less for compliant ones. The percolation of the aggregates is set by the few narrowest gaps along the best path, whereas the moduli average over all gaps, and the stiffness of a gap grows as $\sqrt{R/h}$ on approach of two inclusions~\citep{keller1963conductivity,flaherty1973elastic,kang2020proof}, so that completing a path of inclusions does not by itself create a stiff load path. Even where they percolate, the aggregates do not act as a continuous stiff phase. The FEM stress maps of the most disordered interattractive microstructures illustrate this (Figure~\ref{fig:aggregate_percolation}(c--f)). For stiff inclusions, the stress concentrates near the contacts between neighboring inclusions, in hot spots that remain confined to the isolated aggregates at $\phi=0.3$ (Figure~\ref{fig:aggregate_percolation}(c)) and join into extended high-stress paths through the aggregates at $\phi=0.6$ (Figure~\ref{fig:aggregate_percolation}(d)). Aggregation also raises the mean stress of the stiff inclusions while the stress in the matrix phase barely changes. At the highest area fraction the bulk modulus of both models remains close to the lower Hashin--Shtrikman bound. For compliant inclusions, aggregation lowers the mean stress of the matrix. The load then runs through the matrix around the unloaded aggregates, which, at $\phi=0.6$, reduces the flow of the stress field to a tortuous set of connected ligaments (Figure~\ref{fig:aggregate_percolation}(e, f)). 

An aggregate of inclusions, therefore, may be viewed as a renormalized inclusion. Since linear elasticity has no intrinsic length scale, the growth of the inclusions into larger units cannot by itself change the effective moduli at fixed area fraction. An aggregate differs from a circular solid inclusion, however, in that it contains an intermediary matrix phase --- rendering its renormalized modulus softer or stiffer than a long inclusion --- is irregular in shape, and can connect to other aggregates. A two-level estimate shows that these differences matter. We assign to the aggregate the modulus of a dense hexagonal array, at a local area fraction \rev{$\phi_\mathrm{agg}=0.875$} representative of the narrow gaps, and embed it \rev{at the renormalized area fraction $\phi/\phi_\mathrm{agg}$} either as an isolated circular inclusion in a matrix phase \rev{(the isolated limit)} or as a continuous host around matrix pockets \rev{(the connected limit)}\rev{, the two Hashin--Shtrikman limits of a composite of matrix and aggregates}. For stiff and compliant inclusions alike, these two limits bracket the moduli of both models \rev{at every area fraction; at $\phi=0.6$, for instance, they span $K/K_0=1.07$--$2.27$ for $\gamma=100$, against $1.28$--$1.32$ (FEM) and $1.30$ (DENM) for the most disordered realizations of three replicates, and $0.33$--$0.93$ for $\gamma=0.01$, against $0.49$--$0.50$ (FEM) and $0.65$--$0.66$ (DENM). In contrast, for solid inclusions, which can only be isolated in the matrix, the single-level estimate is the same for inclusions of any size and equals the ordered-lattice modulus, $K/K_0=1$. Within the bracket, the moduli approach the connected limit as the aggregates become better connected. Measured as the position of the FEM bulk modulus between the two limits, from $0$ at the isolated limit to $1$ at the connected limit, it rises from $0.05$ at $\phi=0.3$ to $0.19$ at $\phi=0.7$ for stiff inclusions, and from $0.27$ to $0.77$ for compliant ones}. Aggregation thus acts on the moduli through the internal area fraction and the connectivity of the aggregates, not through their size.

\section{Conclusion}
\label{sec:conclusion}

\rev{Discrete models have long been used to describe how disorder organizes stress transmission in heterogeneous solids, from the force chains of granular packings~\citep{radjai1998bimodal} to the stress chains between pores in bonded porous solids~\citep{laubie2017stress}. In this work, we developed a dual elastic network model (DENM) of two-dimensional fiber composites, in which an inclusion network and a matrix network carry the stress of their own phase. Its spring constants follow from asymptotic homogenization of the ordered hexagonal array and the Hill decomposition, without fitting to the disordered microstructures or to the FEM, so that the DENM reproduces the moduli of the ordered lattice exactly; this is a calibration rather than a test. Compared with finite element solutions of the same microstructures over stiffness contrasts $0.01\le\gamma\le100$, the DENM predicts the partition of the load between the phases, the disorder-induced stiffening of composites with stiff inclusions, and the decline of the stress threshold with disorder for compliant inclusions. It reproduces qualitatively the range and spatial organization of the local stresses and the collapse of the moduli. Because the DENM averages the stress over inclusion sectors and matrix ligaments, it misses the stress concentrations in narrow matrix gaps, and with them the rise of the stress threshold for stiff inclusions; because it deforms too affinely at extreme contrast, it also underestimates the softening of composites with compliant inclusions.}

\rev{Our results support three physical conclusions. First, in the FEM, the sign of the disorder effect on the moduli is that of $\ln\gamma$, and the moduli of each family of microstructures collapse approximately onto empirical master curves of a single variable that combines area fraction, disorder index and contrast. The contrast enters with an effective exponent close to two, which steepens toward the cubic onset expected near unit contrast~\citep{torquato2002random}, and softening is two to three times steeper than stiffening. Second, the local stress reorganizes more than the effective stiffness suggests. For stiff inclusions, the mean stress percolation threshold is significantly more sensitive to $I_\mathrm{d}$ than the effective bulk modulus. However, unlike the force chains of granular packings, the highly stressed regions of uncorrelated microstructures do not form sparse, directional chains but connect gradually as the stress threshold is lowered. Third, along each family of microstructures, the response at fixed area fraction and contrast varies systematically with the disorder index. Interattractive spatial correlation extends the range of disorder, but its effect on the stress distribution is not captured by the disorder index alone. At equal disorder, it weakens the FEM response, and the master curves of the two families scale differently with area fraction and disorder index.}

\rev{Aggregation stiffens composites with stiff inclusions gradually rather than through a percolation transition. Although the aggregates percolate geometrically at large area fractions, neither the moduli nor the stress threshold show a signature of this transition, consistent with \citet{tarasovs2026modelling}'s finite element studies of aligned fibers in which aggregation was shown to raise the transverse stiffness as the nearest-neighbor distance decreased. Because the stiffness of a gap between nearly touching inclusions grows only as the inverse square root of its width~\citep{keller1963conductivity,flaherty1973elastic}, and at finite contrast is limited by the compliance of the inclusions themselves, percolating a path of aggregated inclusions does not by itself generate a percolated stiff load path with a distinguishable signature in $K$ --- this is contrary to the observations of \citet{berlyand2001network}, who, at infinite contrast, $\gamma\to\infty$, demonstrated that the effective conductivity is carried predominantly by a network of narrow gaps. Aggregation acts instead through the internal area fraction and the connectivity of the aggregates. A two-level estimate brackets the moduli of both models between homogenization limits for isolated and connected aggregates, and the most aggregated microstructures remain well below the connected limit even after their aggregates percolate.}

\rev{The DENM thus occupies a middle ground between mean-field homogenization and full-field simulation. With three nodes per inclusion, one in the inclusion network and two in the matrix network, and no parameters fitted to the disordered microstructures, it requires the same input as a homogenization scheme. Yet, unlike such schemes, whose estimates depend on the area fraction and the contrast alone, it responds to the arrangement of the inclusions and resolves the stress of each phase at the scale of the gaps between neighboring inclusions. Unlike spring and lattice networks that represent a single material, its two networks are derived from the moduli of the phases rather than fitted, reproduce the ordered composite exactly at any contrast, and partition the load between inclusions and matrix. Its inclusion network generalizes the network approximation of \citet{berlyand2001network}, which connects Voronoi neighbors by the conductances of their narrow gaps at infinite contrast, to finite contrast and to in-plane elasticity, and the matrix network adds the share of the load carried by the matrix. These features allow it to capture the disorder-induced stiffening of composites with stiff inclusions, the load carried by each phase, and the ranking of the most loaded regions in the load-bearing phase, at a cost low enough to analyze ensembles of microstructures at every level of disorder. Its shortfalls, the softening of composites with compliant inclusions and the stress concentrations within narrow matrix gaps, mark where the network deforms too affinely and where a single stress per site is too coarse. Finally, since material failure of porous solids follows the percolation of overloaded regions~\citep{laubie2017stress}, the stress percolation characterized here suggests a route to the strength of fiber composites, which remains to be tested with failure simulations.}

\section*{CRediT authorship contribution statement}
\textbf{Amirmahdi Rabiee:} Conceptualization, Formal analysis, Investigation. \textbf{Thomas Petersen:} Conceptualization, Formal analysis, Investigation, Writing -- review \& editing, Supervision, Project administration.

\section*{Declaration of competing interest}
The authors declare that they have no known competing financial interests or personal relationships that could have appeared to influence the work reported in this paper.

\section*{Declaration of generative AI and AI-assisted technologies in the writing process}
During the preparation of this work, the authors used Claude (Anthropic), through Claude Code, to assist with implementing the elastic network model into python code and to generate plots. Claude Code was also used to remove grammatical erros and improve the reading of some of the article's text. The authors reviewed, verified and edited the content and take full responsibility for the content of the published article.

\section*{Data availability}
The Python code used to generate the microstructures and their Delaunay and Voronoi graphs, the implementation of the DENM, and the MOOSE input files and meshing scripts of the finite element simulations are available at \url{https://github.com/thomas-petersen-1/matrix-inclusion-dual-network-model}.

\section*{Acknowledgments}
The authors acknowledge the Center for Advanced Research Computing (CARC) at the University of Southern California for providing computing resources that have contributed to the research results reported within this publication. This work was supported by start-up funds from the Viterbi School of Engineering at the University of Southern California.

\appendix

\section{Mathematical derivations}
\label{app:math_derivations}
\subsection{Gradients of the bond strain and angle change}

The nodal forces (\ref{eq:node_force}) and the stiffness matrix $\mathbb{K}$ require the gradients of the bond strain $\epsilon_{ij}$, Eq.~(\ref{eq:bond_strain}), and of the angle change $\Delta\theta_{ijk}$, Eq.~(\ref{eq:angle_change}), with respect to the displacements of the nodes they involve. Since both quantities are linear in the displacements, their gradients are constant vectors determined by the undeformed geometry alone. All vectors below lie in the $\mathbf{e}_1$-$\mathbf{e}_2$ plane, and we make use of the rotation by $+\pi/2$ about $\mathbf{e}_3$,
\begin{equation}
\label{eq:Q_rotation}
\mathbf{Q} = \mathbf{e}_2\otimes\mathbf{e}_1 - \mathbf{e}_1\otimes\mathbf{e}_2,
\qquad
\mathbf{Q}\cdot\mathbf{a} = -a_2\,\mathbf{e}_1 + a_1\,\mathbf{e}_2,
\end{equation}
which permits the out-of-plane component of the cross product of two in-plane vectors to be written as a scalar product, $(\mathbf{a}\times\mathbf{b})\cdot\mathbf{e}_3 = a_1b_2-a_2b_1 = (\mathbf{Q}\cdot\mathbf{a})\cdot\mathbf{b}$.

\paragraph{Bond strain} Writing Eq.~(\ref{eq:bond_strain}) as $\epsilon_{ij}=\mathbf{n}_{ij}\cdot(\mathbf{u}_j-\mathbf{u}_i)/\ell_{ij}$, its gradients with respect to the displacements of the two end nodes are
\begin{equation}
\label{eq:strain_gradient}
\frac{\partial\epsilon_{ij}}{\partial\mathbf{u}_i} = -\frac{\mathbf{n}_{ij}}{\ell_{ij}},
\qquad
\frac{\partial\epsilon_{ij}}{\partial\mathbf{u}_j} = \frac{\mathbf{n}_{ij}}{\ell_{ij}}.
\end{equation}
Only the components of the relative displacement parallel to the link stretch it, and the two gradients sum to zero, such that a rigid translation of the link produces no strain.

\paragraph{Angle change} Using the identity above, each term in Eq.~(\ref{eq:angle_change}) is the rigid rotation of one of the two links meeting at the central node $j$,
\begin{equation}
\label{eq:link_rotation}
\omega_{ji} = \frac{(\mathbf{n}_{ji}\times\mathbf{u}_{ji})\cdot\mathbf{e}_3}{\ell_{ji}} = \frac{(\mathbf{Q}\cdot\mathbf{n}_{ji})\cdot(\mathbf{u}_i-\mathbf{u}_j)}{\ell_{ji}},
\end{equation}
i.e., the component of the relative displacement perpendicular to the link, divided by its length. The angle change $\Delta\theta_{ijk}=\omega_{ji}-\omega_{jk}$ is the difference between the rotations of the two links, and its gradients with respect to the displacements of the three nodes of the angle follow directly,
\begin{subequations}
\label{eq:angle_gradient}
\begin{align}
\frac{\partial\Delta\theta_{ijk}}{\partial\mathbf{u}_i} &= \frac{\mathbf{Q}\cdot\mathbf{n}_{ji}}{\ell_{ji}}, \\
\frac{\partial\Delta\theta_{ijk}}{\partial\mathbf{u}_k} &= -\frac{\mathbf{Q}\cdot\mathbf{n}_{jk}}{\ell_{jk}}, \\
\frac{\partial\Delta\theta_{ijk}}{\partial\mathbf{u}_j} &= -\frac{\partial\Delta\theta_{ijk}}{\partial\mathbf{u}_i}-\frac{\partial\Delta\theta_{ijk}}{\partial\mathbf{u}_k} = \mathbf{Q}\cdot\left(\frac{\mathbf{n}_{jk}}{\ell_{jk}}-\frac{\mathbf{n}_{ji}}{\ell_{ji}}\right),
\end{align}
\end{subequations}
or, in components, $\mathbf{Q}\cdot\mathbf{n}_{ji}=-n^{ji}_2\,\mathbf{e}_1+n^{ji}_1\,\mathbf{e}_2$. The gradient with respect to an outer node is perpendicular to the link connecting it to the central node, and inversely proportional to the length of that link. The three gradients sum to zero, so that a rigid translation does not change the angle. A rigid rotation, $\mathbf{u}_p=\omega\,\mathbf{Q}\cdot\mathbf{x}_p$, rotates every link by the same amount, $\omega_{ji}=\omega_{jk}=\omega$, and hence also leaves the angle unchanged. A uniform dilation, $\mathbf{u}_p=(\langle\epsilon_\mathrm{v}\rangle/2)\,\mathbf{x}_p$, produces relative displacements parallel to every link and thus no rotation, $\omega_{ji}=0$; this is why the three-body interactions are not activated by the affine volumetric strain used to calibrate the two-body stiffnesses in Section~\ref{sec:stiffness_constants}. The same expressions apply to the angles $\Delta\theta_{lom}$ of the matrix network, with the central node $o$ in place of $j$.

\subsection{Stiffness matrix of the tethered dual network}
\label{app:stiffness_matrix}

Substituting Eqs.~(\ref{eq:strain_gradient}) and (\ref{eq:angle_gradient}) into the energies (\ref{eq:two_body_energy}), each two-body spring contributes the $2\times2$ blocks
\begin{equation}
\label{eq:stiffness_blocks_stretch}
\mathbb{K}_{ii}=\mathbb{K}_{jj}=-\mathbb{K}_{ij}=-\mathbb{K}_{ji}=\frac{k_{ij}A_{ij}}{\ell_{ij}^2}\,\mathbf{n}_{ij}\otimes\mathbf{n}_{ij}
\end{equation}
to the stiffness matrix, and each three-body interaction contributes the blocks
\begin{equation}
\label{eq:stiffness_blocks_bend}
\mathbb{K}_{pq} = w_{ijk}A_{ijk}\,\frac{\partial\Delta\theta_{ijk}}{\partial\mathbf{u}_p}\otimes\frac{\partial\Delta\theta_{ijk}}{\partial\mathbf{u}_q},
\qquad p,q\in\{i,j,k\},
\end{equation}
such that the force on node $p$ in Eq.~(\ref{eq:node_force}) is $\mathbf{f}_p=-\sum_q\mathbb{K}_{pq}\cdot\mathbf{u}_q$, the sum running over all nodes $q$ that share an interaction with $p$.

Summing the blocks (\ref{eq:stiffness_blocks_stretch}) and (\ref{eq:stiffness_blocks_bend}) over all interactions of each network yields the stiffness matrices $\mathbb{K}^\mathrm{i}$, acting on the displacements $\mathbf{u}^\mathrm{i}$ of the inclusion nodes, and $\mathbb{K}^\mathrm{m}$, acting on the displacements $\mathbf{u}^\mathrm{m}$ of the matrix nodes. The tether (\ref{eq:tether}) is written $\mathbf{u}^\mathrm{i}=\boldsymbol{\Lambda}\cdot\mathbf{u}^\mathrm{m}$, where the $2\times2$ block $(i,o)$ of the matrix $\boldsymbol{\Lambda}$ is $\lambda_{io}\mathbf{I}$ for $o\in\mathcal{T}_i$ and zero otherwise. The free energy (\ref{eq:elastic_free_energy}) then becomes $\psi=\frac{1}{2}\,\mathbf{u}^\mathrm{m}\cdot\mathbb{K}\cdot\mathbf{u}^\mathrm{m}$, with the stiffness matrix of the tethered dual network
\begin{equation}
\label{eq:stiffness_matrix}
\mathbb{K} = \mathbb{K}^\mathrm{m} + \boldsymbol{\Lambda}^\mathsf{T}\cdot\mathbb{K}^\mathrm{i}\cdot\boldsymbol{\Lambda},
\end{equation}
in which the second term is the stiffness of the inclusion network carried over to the matrix nodes. The forces $\mathbf{f}^\mathrm{m}=-\mathbb{K}\cdot\mathbf{u}^\mathrm{m}$ reproduce Eq.~(\ref{eq:node_force_total}) for every matrix node, the factor $\boldsymbol{\Lambda}^\mathsf{T}$ returning the inclusion-network forces to the vertices of the cages. Inserting the decomposition (\ref{eq:affine_decomposition}), the force balance (\ref{eq:force_balance}) reads
\begin{equation}
\label{eq:linear_system}
\mathbb{K}\cdot\delta\mathbf{u}^\mathrm{m} = \mathbf{F}^\mathrm{aff}, \qquad \mathbf{F}^\mathrm{aff} = -\mathbb{K}\cdot\mathbf{u}^\mathrm{m,aff},
\end{equation}
where $\mathbf{u}^\mathrm{m,aff}$ collects the affine displacements $\mathbf{E}\cdot\mathbf{x}_o$ of the matrix nodes. On the ordered lattice under volumetric strain, the affine field is already in equilibrium, $\mathbf{F}^\mathrm{aff}=\mathbf{0}$, and the fluctuations vanish; under simple shear, the two sublattices of the honeycomb matrix network translate relative to each other (Section~\ref{sec:spring_constants}), a non-affine relaxation accounted for by the relaxed three-body stiffness of the matrix. In practice, $\mathbb{K}^\mathrm{i}$ and $\mathbb{K}^\mathrm{m}$ are assembled as one block-diagonal matrix on the displacements of both networks, and the system is solved with Lagrange multipliers that enforce the tether, $\delta\mathbf{u}^\mathrm{i}-\boldsymbol{\Lambda}\cdot\delta\mathbf{u}^\mathrm{m}=\mathbf{0}$, together with the condition that the fluctuations have zero mean, which removes the rigid-body translation of the periodic cell; eliminating the multipliers recovers Eq.~(\ref{eq:linear_system}).

\section{Asymptotic homogenization of a hexagonal fiber array}
\label{sec:AHMT}

\citet{bravo2012unified} derived closed-form expressions for the transverse moduli of a periodic hexagonal array of circular fibers by two-scale asymptotic homogenization, resulting in a series in the normalized fiber radius $\rho=R/\ell$. We use the expressions truncated at second order. Written in terms of our stiffness ratios, the bulk modulus reads
\begin{equation}
\label{eq:AHMT_bulk}
\tilde{K}^\mathrm{hom}_\mathrm{AHMT}(\phi) = (1-\phi)\kappa_\mathrm{m} + \phi\kappa_\mathrm{i} - \phi\left(\kappa_\mathrm{m}-\kappa_\mathrm{i}\right)^2\mathcal{K},
\qquad
\mathcal{K} = C\left[1-\phi + \frac{5(1+\eta_\mathrm{m})\,B\,C\,S_6^2\,\rho^{12}}{1+\rho^{10}\left(A\,r + B\,g + 5BD\,S_6^2\,\rho^2\right)}\right],
\end{equation}
and the shear modulus reads
\begin{equation}
\label{eq:AHMT_shear}
\tilde{G}^\mathrm{hom}_\mathrm{AHMT}(\phi) = 1 - \phi(1-\gamma)\,\mathcal{M},
\qquad
\mathcal{M} = \frac{1+\eta_\mathrm{m}}{(1+\eta_\mathrm{m}\gamma)\left(1+\rho^2 H - I\right)}.
\end{equation}
Above, $\eta_\mathrm{m}=1+2/\kappa_\mathrm{m}$ and $\eta_\mathrm{i}=1+2\gamma/\kappa_\mathrm{i}$ are the Kolosov-type constants of the two phases,
\begin{equation}
\label{eq:AHMT_coefficients_1}
\begin{split}
A &= \frac{(\eta_\mathrm{m}\gamma-\eta_\mathrm{i})B}{\eta_\mathrm{i}+\gamma}, &
B &= \frac{1-\gamma}{1+\eta_\mathrm{m}\gamma}, &
C &= \frac{1}{1+\kappa_\mathrm{m}\phi+\kappa_\mathrm{i}(1-\phi)}, &
D &= 2\left(\frac{\kappa_\mathrm{i}}{\kappa_\mathrm{m}}-1\right)C,
\end{split}
\end{equation}
and
\begin{equation}
\label{eq:AHMT_coefficients_2}
\begin{split}
r &= 152460\,S_{12}^2\,\rho^{14}, &
g &= 1260\,T_{11} - 4620\,S_{12}\,\rho^2, &
\\
H &= 5A\,S_6^2\,\rho^{10} + \frac{2\pi}{\sqrt{3}}B\,\eta_\mathrm{m}, &
I &= \frac{3B^2\rho^8\left(15S_6\,\rho^2-4T_5\right)^2}{1+100A\,S_6^2\,\rho^{12}},
\end{split}
\end{equation}
with the lattice sums of the hexagonal array $S_6=5.8630316$, $S_{12}=6.0009640$, $T_5=5.6568027$, and $T_{11}=6.0301854$. The expressions are defined up to close packing, $\phi\leq\phi_\mathrm{c}$, where neighboring fibers touch; this limit follows from the geometry of the array rather than being imposed.

\clearpage

\bibliographystyle{cas-model2-names}
\bibliography{references}

@article{sheinman2012nonlinear,
  title={Nonlinear effective-medium theory of disordered spring networks},
  author={Sheinman, M and Broedersz, CP and MacKintosh, FC},
  journal={Physical Review E—Statistical, Nonlinear, and Soft Matter Physics},
  volume={85},
  number={2},
  pages={021801},
  year={2012},
  publisher={APS},
  doi={10.1103/PhysRevE.85.021801}
}

@article{petersen2016early,
  title={Early-age stress and pressure developments in a wellbore cement liner: Application to eccentric geometries},
  author={Petersen, Thomas and Ulm, Franz-Josef},
  journal={Journal of Applied Mechanics},
  volume={83},
  number={9},
  pages={091012},
  year={2016},
  publisher={American Society of Mechanical Engineers}
}

@article{ulm2004concrete,
  title={Is concrete a poromechanics materials?—A multiscale investigation of poroelastic properties},
  author={Ulm, F-J and Constantinides, Georgios and Heukamp, Franz H},
  journal={Materials and structures},
  volume={37},
  number={1},
  pages={43--58},
  year={2004},
  publisher={Springer},
  doi={10.1007/BF02481626}
}

@article{alava2006statistical,
  title={Statistical models of fracture},
  author={Alava, Mikko J and Nukala, Phani KVV and Zapperi, Stefano},
  journal={Advances in Physics},
  volume={55},
  number={3-4},
  pages={349--476},
  year={2006},
  publisher={Taylor \& Francis}
}

@article{christoffersen1981micromechanical,
  title={A micromechanical description of granular material behavior},
  author={Christoffersen, Jes and Mehrabadi, Morteza Monte and Nemat-Nasser, Sia},
  journal={Journal of Applied Mechanics},
  volume={48},
  number={2},
  pages={339--344},
  year={1981}
}

@article{li2003estimates,
  title={Estimates for elliptic systems from composite material},
  author={Li, Yanyan and Nirenberg, Louis},
  journal={Communications on Pure and Applied Mathematics},
  volume={56},
  number={7},
  pages={892--925},
  year={2003},
  doi={10.1002/cpa.10079}
}

@article{batchelor1977thermal,
  title={Thermal or electrical conduction through a granular material},
  author={Batchelor, George K. and O'Brien, Richard W.},
  journal={Proceedings of the Royal Society of London. A. Mathematical and Physical Sciences},
  volume={355},
  number={1682},
  pages={313--333},
  year={1977},
  doi={10.1098/rspa.1977.0100}
}

@article{tandon1984effect,
  title={The effect of aspect ratio of inclusions on the elastic properties of unidirectionally aligned composites},
  author={Tandon, Gp P and Weng, Gj J},
  journal={Polymer composites},
  volume={5},
  number={4},
  pages={327--333},
  year={1984},
  publisher={Wiley Online Library}
}

@article{benveniste1987new,
  title={A new approach to the application of Mori-Tanaka's theory in composite materials},
  author={Benveniste, Yakov},
  journal={Mechanics of materials},
  volume={6},
  number={2},
  pages={147--157},
  year={1987},
  publisher={Elsevier}
}

@inbook{AshcroftMermin1976Ch4,
  author    = {Neil W. Ashcroft and N. David Mermin},
  title     = {Solid State Physics},
  chapter   = {4},
  chaptertitle = {Determination of Crystal Structures by X-ray Diffraction},
  publisher = {Holt, Rinehart and Winston},
  year      = {1976},
  address   = {New York},
  isbn      = {978-0030839931}
}

@article{admal2010unified,
  title={A unified interpretation of stress in molecular systems},
  author={Admal, Nikhil Chandra and Tadmor, Ellad B},
  journal={Journal of elasticity},
  volume={100},
  number={1},
  pages={63--143},
  year={2010},
  publisher={Springer}
}

@article{sahimi1993mechanics,
  title={Mechanics of disordered solids. II. Percolation on elastic networks with bond-bending forces},
  author={Sahimi, Muhammad and Arbabi, Sepehr},
  journal={Physical Review B},
  volume={47},
  number={2},
  pages={703},
  year={1993},
  publisher={APS}
}

@book{dormieux2006microporomechanics,
  title={Microporomechanics},
  author={Dormieux, Luc and Kondo, Djim{\'e}do and Ulm, Franz-Josef},
  year={2006},
  publisher={John Wiley \& Sons}
}

@article{mori1973average,
  title={Average stress in matrix and average elastic energy of materials with misfitting inclusions},
  author={Mori, Tanaka and Tanaka, Kohichi},
  journal={Acta metallurgica},
  volume={21},
  number={5},
  pages={571--574},
  year={1973},
  publisher={Elsevier},
  doi={10.1016/0001-6160(73)90064-3}
}

@article{zaoui2002continuum,
  title={Continuum micromechanics: survey},
  author={Zaoui, Andr{\'e}},
  journal={Journal of Engineering Mechanics},
  volume={128},
  number={8},
  pages={808--816},
  year={2002},
  publisher={American Society of Civil Engineers},
  doi={10.1061/(ASCE)0733-9399(2002)128:8(808)}
}

@article{eshelby1957determination,
  title={The determination of the elastic field of an ellipsoidal inclusion, and related problems},
  author={Eshelby, John Douglas},
  journal={Proceedings of the royal society of London. Series A. Mathematical and physical sciences},
  volume={241},
  number={1226},
  pages={376--396},
  year={1957},
  publisher={The Royal Society London}
}

@article{laubie2017stress,
  title={Stress transmission and failure in disordered porous media},
  author={Laubie, Hadrien and Radjai, Farhang and Pellenq, Roland and Ulm, Franz-Josef},
  journal={Physical review letters},
  volume={119},
  number={7},
  pages={075501},
  year={2017},
  publisher={APS},
  doi={10.1103/PhysRevLett.119.075501}
}

@article{ostoja2002lattice,
  title={Lattice models in micromechanics},
  author={Ostoja-Starzewski, Martin},
  journal={Appl. Mech. Rev.},
  volume={55},
  number={1},
  pages={35--60},
  year={2002},
  doi={10.1115/1.1432990}
}

@article{picu2011mechanics,
  title={Mechanics of random fiber networks—a review},
  author={Picu, RC},
  journal={Soft Matter},
  volume={7},
  number={15},
  pages={6768--6785},
  year={2011},
  publisher={Royal Society of Chemistry}
}

@article{gillies2011structure,
  title={Structure and function of the skeletal muscle extracellular matrix},
  author={Gillies, Allison R and Lieber, Richard L},
  journal={Muscle \& nerve},
  volume={44},
  number={3},
  pages={318--331},
  year={2011},
  publisher={Wiley Online Library},
  doi={10.1002/mus.22094}
}

@article{bakis2002fiber,
  title={Fiber-reinforced polymer composites for construction—State-of-the-art review},
  author={Bakis, Charles E and Bank, Lawrence C and Brown, VLet and Cosenza, Edoardo and Davalos, JF and Lesko, JJ and Machida, A and Rizkalla, SH and Triantafillou, TC},
  journal={Journal of composites for construction},
  volume={6},
  number={2},
  pages={73--87},
  year={2002},
  publisher={American Society of Civil Engineers},
  doi={10.1061/(ASCE)1090-0268(2002)6:2(73)
}
}

@book{sahimi1994applications,
  title={Applications of percolation theory},
  author={Sahimi, Muhammad and Chelidze, T},
  volume={258},
  year={1994},
  publisher={Springer}
}

@article{jacobs1995generic,
  title={Generic rigidity percolation: the pebble game},
  author={Jacobs, Donald J and Thorpe, Michael F},
  journal={Physical review letters},
  volume={75},
  number={22},
  pages={4051},
  year={1995},
  publisher={APS}
}

@article{kantor1984elastic,
  title={Elastic properties of random percolating systems},
  author={Kantor, Yacov and Webman, Itzhak},
  journal={Physical Review Letters},
  volume={52},
  number={21},
  pages={1891},
  year={1984},
  publisher={APS}
}

@article{feng1984percolation,
  title={Percolation on elastic networks: new exponent and threshold},
  author={Feng, Shechao and Sen, Pabitra N},
  journal={Physical review letters},
  volume={52},
  number={3},
  pages={216},
  year={1984},
  publisher={APS}
}

@article{Delaunay1934,
  author  = {Delaunay, Boris},
  title   = {Sur la sph{\`e}re vide. A la m{\'e}moire de Georges Vorono{\"i}},
  journal = {Bulletin de l'Acad{\'e}mie des Sciences de l'URSS.
             Classe des sciences math{\'e}matiques et naturelles},
  year    = {1934},
  number  = {6},
  pages   = {793--800}
}

@book{torquato2002random,
  title={Random Heterogeneous Materials: Microstructure and Macroscopic Properties},
  author={Torquato, Salvatore},
  series={Interdisciplinary Applied Mathematics},
  volume={16},
  year={2002},
  publisher={Springer},
  address={New York},
  doi={10.1007/978-1-4757-6355-3}
}

@phdthesis{silnutzer1972effective,
  title={Effective Constants of Statistically Homogeneous Materials},
  author={Silnutzer, N. R.},
  school={University of Pennsylvania},
  address={Philadelphia},
  year={1972}
}

@article{milton1982bounds,
  title={Bounds on the elastic and transport properties of two-component composites},
  author={Milton, Graeme W.},
  journal={Journal of the Mechanics and Physics of Solids},
  volume={30},
  number={3},
  pages={177--191},
  year={1982},
  doi={10.1016/0022-5096(82)90022-9}
}

@article{voronoi1908nouvelles,
  title={Nouvelles applications des param{\`e}tres continus {\`a} la th{\'e}orie des formes quadratiques. Deuxi{\`e}me m{\'e}moire. Recherches sur les parall{\'e}llo{\`e}dres primitifs.},
  author={Voronoi, Georges},
  journal={Journal f{\"u}r die reine und angewandte Mathematik (Crelles Journal)},
  volume={1908},
  number={134},
  pages={198--287},
  year={1908},
  publisher={De Gruyter Berlin, New York}
}

@article{ortega2011homogenization,
  title={Homogenization of cohesive-frictional strength properties of porous composites: Linear comparison composite approach},
  author={Ortega, J Alberto and Gathier, Benjamin and Ulm, Franz-Josef},
  journal={Journal of Nanomechanics and Micromechanics},
  volume={1},
  number={1},
  pages={11--23},
  year={2011},
  publisher={American Society of Civil Engineers},
  doi={10.1061/(ASCE)NM.2153-5477.0000025}
}

@article{didonna2005nonaffine,
  title={Nonaffine correlations in random elastic media},
  author={DiDonna, BA and Lubensky, TC},
  journal={Physical Review E—Statistical, Nonlinear, and Soft Matter Physics},
  volume={72},
  number={6},
  pages={066619},
  year={2005},
  publisher={APS},
  doi={10.1103/PhysRevE.72.066619}
}

@article{kabla2007nonlinear,
  title={Nonlinear mechanics of soft fibrous networks},
  author={Kabla, A and Mahadevan, L},
  journal={Journal of The Royal Society Interface},
  volume={4},
  number={12},
  pages={99--106},
  year={2007},
  publisher={The Royal Society London},
  doi={10.1098/rsif.2006.0151}
}

@article{laubie2017disorder,
  title={Disorder-induced stiffness degradation of highly disordered porous materials},
  author={Laubie, Hadrien and Monfared, Siavash and Radjai, Farhang and Pellenq, Roland and Ulm, Franz-Josef},
  journal={Journal of the Mechanics and Physics of Solids},
  volume={106},
  pages={207--228},
  year={2017},
  publisher={Elsevier},
  doi={10.1016/j.jmps.2017.05.008}
}

@article{gaharwar2014nanocomposite,
  title={Nanocomposite hydrogels for biomedical applications},
  author={Gaharwar, Akhilesh K and Peppas, Nicholas A and Khademhosseini, Ali},
  journal={Biotechnology and bioengineering},
  volume={111},
  number={3},
  pages={441--453},
  year={2014},
  publisher={Wiley Online Library},
  doi={10.1002/bit.25160}
}

@article{zollfrank2004microstructure,
  title={Microstructure and phase morphology of wood derived biomorphous SiSiC-ceramics},
  author={Zollfrank, Cordt and Sieber, Heino},
  journal={Journal of the European Ceramic Society},
  volume={24},
  number={2},
  pages={495--506},
  year={2004},
  publisher={Elsevier},
  doi={10.1016/S0955-2219(03)00200-0}
}

@article{agarwal2006raman,
  title={Raman imaging to investigate ultrastructure and composition of plant cell walls: distribution of lignin and cellulose in black spruce wood (Picea mariana)},
  author={Agarwal, Umesh P},
  journal={Planta},
  volume={224},
  number={5},
  pages={1141--1153},
  year={2006},
  publisher={Springer},
  doi={10.1007/s00425-006-0295-z}
}

@article{van2019emergence,
  title={Emergence of tissue-like mechanics from fibrous networks confined by close-packed cells},
  author={Van Oosten, Anne SG and Chen, Xingyu and Chin, LiKang and Cruz, Katrina and Patteson, Alison E and Pogoda, Katarzyna and Shenoy, Vivek B and Janmey, Paul A},
  journal={Nature},
  volume={573},
  number={7772},
  pages={96--101},
  year={2019},
  publisher={Nature Publishing Group UK London},
  doi={10.1038/s41586-019-1516-5}
}

@article{alexander1998amorphous,
  title={Amorphous solids: their structure, lattice dynamics and elasticity},
  author={Alexander, Shlomo},
  journal={Physics reports},
  volume={296},
  number={2-4},
  pages={65--236},
  year={1998},
  publisher={Elsevier},
  doi={10.1016/S0370-1573(97)00069-0}
}

@article{milton1981bounds_b,
  title={Bounds on the transport and optical properties of a two-component composite material},
  author={Milton, Graeme W},
  journal={Journal of Applied Physics},
  volume={52},
  number={8},
  pages={5294--5304},
  year={1981},
  publisher={American Institute of Physics}
}

@article{milton1981bounds_a,
  title={Bounds on the electromagnetic, elastic, and other properties of two-component composites},
  author={Milton, GW},
  journal={Physical Review Letters},
  volume={46},
  number={8},
  pages={542},
  year={1981},
  publisher={APS}
}

@article{gorgogianni2025correlation,
  title={Correlation function-dependent bounds and Mori--Tanaka effective stiffness estimates: A numerical validation study on biphase transversely isotropic composites},
  author={Gorgogianni, Anna and Arson, Chlo{\'e}},
  journal={Mechanics of Materials},
  pages={105580},
  year={2025},
  publisher={Elsevier}
}

@book{okabe2000spatial,
  title={Spatial Tessellations: Concepts and Applications of Voronoi Diagrams},
  author={Okabe, Atsuyuki and Boots, Barry and Sugihara, Kokichi and Chiu, Sung Nok},
  edition={2},
  series={Wiley Series in Probability and Statistics},
  year={2000},
  publisher={John Wiley \& Sons},
  address={Chichester}
}

@article{bravo2012unified,
  title={Unified analytical formulae for the effective properties of periodic fibrous composites},
  author={Bravo-Castillero, Julián and Guinovart-Díaz, Raúl and Rodríguez-Ramos, Reinaldo and Sabina, Federico J. and Brenner, Renald},
  journal={Materials Letters},
  volume={73},
  pages={68--71},
  year={2012},
  publisher={Elsevier},
  doi={10.1016/j.matlet.2011.12.106}
}

@article{harbour2025moose,
   title = {4.0 {MOOSE}: Enabling massively parallel Multiphysics simulation},
 journal = {SoftwareX},
  volume = {31},
   pages = {102264},
    year = {2025},
    issn = {2352-7110},
     doi = {https://doi.org/10.1016/j.softx.2025.102264},
     url = {https://www.sciencedirect.com/science/article/pii/S2352711025002316},
  author = {Logan Harbour and Guillaume Giudicelli and Alexander D. Lindsay and Peter German and
            Joshua Hansel and Casey Icenhour and Mengnan Li and Jason M. Miller and Roy H. Stogner and
            Patrick Behne and Daniel Yankura and Zachary M. Prince and Corey DeChant and Daniel Schwen and
            Benjamin W. Spencer and Mauricio Tano and Namjae Choi and Yaqi Wang and Max Nezdyur and
            Yinbin Miao and Tianchen Hu and Shikhar Kumar and Christopher Matthews and Brandon Langley and
            Nuno Nobre and Alexander Blair and Chris MacMackin and Henrique Bergallo Rocha and
            Edward Palmer and Jesse Carter and J{\"o}rg Meier and Andrew E. Slaughter and David Andr{\v{s}} and
            Robert W. Carlsen and Fande Kong and Derek R. Gaston and Cody J. Permann}
}

@article{geuzaine2009gmsh,
  title={Gmsh: A 3-D finite element mesh generator with built-in pre- and post-processing facilities},
  author={Geuzaine, Christophe and Remacle, Jean-Fran{\c{c}}ois},
  journal={International Journal for Numerical Methods in Engineering},
  volume={79},
  number={11},
  pages={1309--1331},
  year={2009},
  publisher={Wiley}
}

@article{floater2003mean,
  title={Mean value coordinates},
  author={Floater, Michael S},
  journal={Computer Aided Geometric Design},
  volume={20},
  number={1},
  pages={19--27},
  year={2003},
  publisher={Elsevier}
}

@article{radjai1998bimodal,
  title={Bimodal character of stress transmission in granular packings},
  author={Radjai, Farhang and Wolf, Dietrich E. and Jean, Michel and Moreau, Jean-Jacques},
  journal={Physical Review Letters},
  volume={80},
  number={1},
  pages={61--64},
  year={1998},
  publisher={APS},
  doi={10.1103/PhysRevLett.80.61}
}

@article{newman2000efficient,
  title={Efficient {Monte Carlo} algorithm and high-precision results for percolation},
  author={Newman, M. E. J. and Ziff, R. M.},
  journal={Physical Review Letters},
  volume={85},
  number={19},
  pages={4104--4107},
  year={2000},
  publisher={APS},
  doi={10.1103/PhysRevLett.85.4104}
}

@article{newman2001fast,
  title={Fast {Monte Carlo} algorithm for site or bond percolation},
  author={Newman, M. E. J. and Ziff, R. M.},
  journal={Physical Review E},
  volume={64},
  number={1},
  pages={016706},
  year={2001},
  publisher={APS},
  doi={10.1103/PhysRevE.64.016706}
}

@article{pathak2017force,
  title={Force percolation transition of jammed granular systems},
  author={Pathak, Sudhir N. and Esposito, Valentina and Coniglio, Antonio and Pica Ciamarra, Massimo},
  journal={Physical Review E},
  volume={96},
  number={4},
  pages={042901},
  year={2017},
  publisher={APS},
  doi={10.1103/PhysRevE.96.042901}
}

@article{keller1963conductivity,
  title={Conductivity of a medium containing a dense array of perfectly conducting spheres or cylinders or nonconducting cylinders},
  author={Keller, Joseph B.},
  journal={Journal of Applied Physics},
  volume={34},
  number={4},
  pages={991--993},
  year={1963},
  doi={10.1063/1.1729580}
}

@article{flaherty1973elastic,
  title={Elastic behavior of composite media},
  author={Flaherty, Joseph E. and Keller, Joseph B.},
  journal={Communications on Pure and Applied Mathematics},
  volume={26},
  number={4},
  pages={565--580},
  year={1973},
  doi={10.1002/cpa.3160260409}
}

@article{kang2020proof,
  title={A proof of the {F}laherty--{K}eller formula on the effective property of densely packed elastic composites},
  author={Kang, Hyeonbae and Yu, Sanghyeon},
  journal={Calculus of Variations and Partial Differential Equations},
  volume={59},
  number={1},
  pages={22},
  year={2020},
  doi={10.1007/s00526-019-1692-z}
}

@article{berlyand2001network,
  title={Network approximation in the limit of small interparticle distance of the effective properties of a high-contrast random dispersed composite},
  author={Berlyand, Leonid and Kolpakov, Alexander},
  journal={Archive for Rational Mechanics and Analysis},
  volume={159},
  number={3},
  pages={179--227},
  year={2001},
  doi={10.1007/s002050100142}
}

@article{tarasovs2026modelling,
  title={Modelling the effect of fiber distribution on the transverse mechanical characteristics of unidirectionally reinforced continuous-fiber composite},
  author={Tarasovs, Sergejs and Modniks, Janis and Bercini Martins, Andrea and Scheffler, Christina and Andersons, Janis},
  journal={arXiv preprint arXiv:2605.28446},
  year={2026}
}

@article{segurado2003numerical,
  title={A numerical investigation of the effect of particle clustering on the mechanical properties of composites},
  author={Segurado, Javier and Gonz{\'a}lez, Carlos and Llorca, Javier},
  journal={Acta Materialia},
  volume={51},
  number={8},
  pages={2355--2369},
  year={2003},
  doi={10.1016/S1359-6454(03)00043-0}
}

@article{chen2016elasticity,
  title={Elasticity of random multiphase materials: percolation of the stiffness tensor},
  author={Chen, Ying and Schuh, Christopher A.},
  journal={Journal of Statistical Physics},
  volume={162},
  number={1},
  pages={232--241},
  year={2016},
  doi={10.1007/s10955-015-1387-6}
}

\end{document}